\documentclass[aps, pra, reprint, superscriptaddress, longbibliography]{revtex4-2}

\usepackage{graphicx}
\usepackage{todo}
\usepackage{amsmath, amssymb}
\usepackage[utf8]{inputenc}
\usepackage{braket}

\usepackage{color}
\usepackage{hyperref}

\begin{document}

\title{Coherence-Based Entropy Production and Quantum Fluctuation Theorems in the Two-Point Measurement Scheme}

\author{Roson Nongthombam}
\email{n.roson@iitg.ac.in}
\affiliation{Department of Physics, Indian Institute of Technology Guwahati, Guwahati-781039, India}

\author{Amarendra~K.~Sarma}
\email{aksarma@iitg.ac.in}
\affiliation{Department of Physics, Indian Institute of Technology Guwahati, Guwahati-781039, India}

\date{\today}

\begin{abstract}
Quantum coherence in a given basis is destroyed when a quantum system is measured projectively in that basis. The presence of quantum coherence, together with its measurement-induced destruction, can lead to deviations between classical fluctuation theorems and their quantum counterparts, particularly when thermodynamic quantities are defined through two-point measurement (TPM) schemes. 
In this work, we define an entropy production termed coherence entropy (CE), which incorporates the effects of quantum coherence generated during the evolution and enables comparison with conventional TPM entropy within the quantum-jump trajectory framework. The proposed quantity characterises the role of quantum coherence through the extent to which the reverse process fails to recover the initial state of the forward process. 
In the absence of coherence, the CE  reduces to the TPM entropy. 
We show that the CE satisfies integral fluctuation theorem when the system is initially prepared in a pure state. Furthermore, it provides an upper bound on the average TPM entropy for an initially thermal state and a lower bound for an initially pure state. 
We illustrate these results using a two-level quantum system governed by a Lindblad master equation. We show that, even in the absence of quantum jumps, where the evolution is governed by an effective non-Hermitian Hamiltonian, the CE captures entropy production associated with the coherent dynamics. Remarkably, the correction to the TPM entropy production arising from quantum coherence, and consequently the corresponding bounds, can be determined solely from information about the first quantum jump in the forward trajectory. 
Our results demonstrate CE as a useful framework for characterizing entropy production in open quantum systems exhibiting quantum coherence.

\end{abstract}

\maketitle
\section{Introduction}
\label{sec:introduction}

In macroscopic systems, fluctuations are generally suppressed by statistical averaging, making average thermodynamic quantities a good approximation. However, in microscopic systems, fluctuations become significant, requiring thermodynamic quantities such as work, heat, and entropy production to be treated as stochastic variables defined for individual realizations (trajectories). This is particularly important in nonequilibrium processes, where fluctuations play a central role in determining thermodynamic behavior. Fluctuation theorems (FTs) establish general relations governing these fluctuations, extending the conventional laws of thermodynamics to the microscopic and nonequilibrium regimes \cite{Jarzynski2011,Esposito2009,Campisi2011,Jarzynski1997,Crooks1999,Crooks2008,Seifert2005}.

In nonequilibrium thermodynamics of microscopic systems, fluctuations of thermodynamic quantities, particularly work and entropy production, are described in terms of stochastic trajectories. By comparing the probabilities of forward and time-reversed trajectories, one can characterize entropy production along individual realizations and establish fluctuation theorems that relate microscopic dynamics to macroscopic thermodynamic behavior. These fluctuation theorems for classical \cite{Liphardt2002,Ritort2002,Toyabe2010,Saira2012,Berut2013} and quantum \cite{Batalhao2014,Naghiloo2018,Naghiloo2020,Rossi2020,Alonso2016,DiStefano2018} systems have been extensively studied and experimentally verified.

Extending this framework to quantum systems, however, introduces fundamental challenges. At the microscopic scale, quantum effects such as superposition and coherence become increasingly relevant. Unlike classical systems, quantum systems do not generally admit well-defined phase-space trajectories, making it nontrivial to define thermodynamic quantities, such as work, for individual realizations. Moreover, measurements used to characterize these quantities can alter the quantum state and influence its subsequent evolution, an effect known as measurement backaction \cite{Manzano2022,Allahverdyan2014,PerarnauLlobet2017,Landi2021,Yi2013}.

A standard approach to defining quantum work fluctuations is the two-point measurement (TPM) scheme, in which projective energy measurements are performed at the initial and final times of the evolution, with the difference between the measured energies defining the fluctuating work \cite{Talkner2007, Manzano2018,Manzano2015,Morikuni2017,Kafri2012,Kiely2023}. 
Although this approach provides a consistent framework for initial states that are diagonal in the energy eigenbasis, its extension to states with initial energy-basis coherence is problematic \cite{Allahverdyan2014}. 
Furthermore, coherent evolution can generate quantum coherence during the subsequent evolution in both the forward and reverse processes, which is then destroyed by the final projective measurement.
Consequently, the TPM scheme does not fully retain the contributions of quantum coherence to thermodynamic fluctuations, particularly those associated with coherence present in the initial state and its subsequent evolution \cite{Allahverdyan2014,PerarnauLlobet2017}. Alternative approaches, including those based on positive operator-valued measures (POVMs), have therefore been investigated to extend the description of work fluctuations to initially coherent states \cite{PerarnauLlobet2017,Talkner2007}. Nevertheless, defining quantum work statistics that simultaneously account for coherence and reproduce the standard TPM results remains a fundamental challenge \cite{PerarnauLlobet2017}.

Fluctuation theorems that account for quantum coherence have been investigated both within the TPM scheme and in the context of continuously monitored open quantum systems \cite{Leggio2013,Kwon2019,Cwiklinski2015,Santos2019,Rodrigues2019,Campbell2026, Maeda2023}. In the latter, the system interacts with an environment that is continuously measured, and the resulting measurement backaction generates individual quantum trajectories.
In an attempt to account for quantum coherence in quantifying thermodynamic quantities, particularly entropy production, in fluctuating microscopic quantum systems, we define an entropy production termed coherence entropy (CE) within the quantum-jump unraveling trajectory framework. This quantity captures quantum coherence generated during the evolution, through the inability of a quantum system to recover its initial state along an individual trajectory under the corresponding reverse process. Specifically, starting from a forward TPM trajectory, we consider the corresponding reverse evolution and perform the final measurement in the pointer-state basis associated with the state reached under the reverse dynamics. 

Using the fluctuation theorem associated with CE, we derive bounds on the conventional TPM entropy: an upper bound for initially thermal mixed states and a lower bound for initially pure states. In the absence of quantum coherence, CE reduces to the conventional TPM entropy, recovering the corresponding equality. We illustrate these results using a two-level system governed by Lindblad dynamics. We show that CE captures contributions arising from non-Hermitian no-jump evolution that are not accounted for by the TPM entropy. Furthermore, the derived bounds exhibit an oscillatory dependence on the final measurement time, reflecting the evolution of quantum coherence. Notably, for an initially pure state, the integral fluctuation theorem (IFT) is satisfied for CE, whereas the conventional TPM scheme can exhibit absolute irreversibility.
Remarkably, the bounds can be determined solely from information about the first quantum jump in the forward process.

An important distinction is that the IFT for CE does not arise merely from redefining entropy by incorporating the right-hand side of an existing fluctuation theorem into the entropy definition and setting its average equal to unity. In such a construction, the additional contribution is a constant common to all trajectories, whereas in our approach, the coherence contribution is a trajectory-dependent fluctuating quantity with a specific physical meaning associated with the coherence generated during the system's evolution. Furthermore, unlike approaches that rely solely on measurements in the pointer-state basis, which can lead to extra irreversibility \cite{Manikandan2019,Funo2015,Dressel2017,Harrington2019,Leggio2013,Maeda2023}, our construction retains a direct connection with the conventional TPM scheme, allowing us to compare the corresponding entropy productions. It also accounts for entropy production associated with the thermal bath coupled to the environment. 
Furthermore, the analysis of initial-state recovery considered here is based on a fictitious reverse process, which is used to quantify the presence of coherence in the CE production. This approach differs from that of Ref.~\cite{Kwon2019}, where actual backward maps, such as the Petz recovery map, are used to study state recovery in the presence of coherence. Such maps are generally associated with the average dynamics rather than individual quantum trajectories.
Moreover, our results highlight the role of quantum coherence in entropy production and establish CE as a complementary description of quantum thermodynamic fluctuations.

The paper is organised as follows. In Sec. \ref{sec:TPM of a continuously measured quantum system}, we briefly introduce the continuous measurement of a quantum system interacting with an environment that is, in turn, coupled to a bath. We then introduce a general TPM scheme in which the initial and final measurement bases are arbitrary. Based on this framework, we define the coherence entropy (CE) and discuss its fluctuation properties. In Sec. \ref{sec:Application to two level system under Lindblad dynamic}, we apply the results developed in Sec. \ref{sec:TPM of a continuously measured quantum system} to a two-level system governed by Lindblad dynamics and discuss the resulting effects of quantum coherence on entropy production. Finally, we present our conclusions in Sec. \ref{Conclusion}.


\section{TPM Scheme for a Continuously Monitored Quantum System}
\label{sec:TPM of a continuously measured quantum system}
\subsection{TPM Entropy and Coherence Entropy CE}
\begin{figure*}
\centering
\includegraphics[width=140mm]{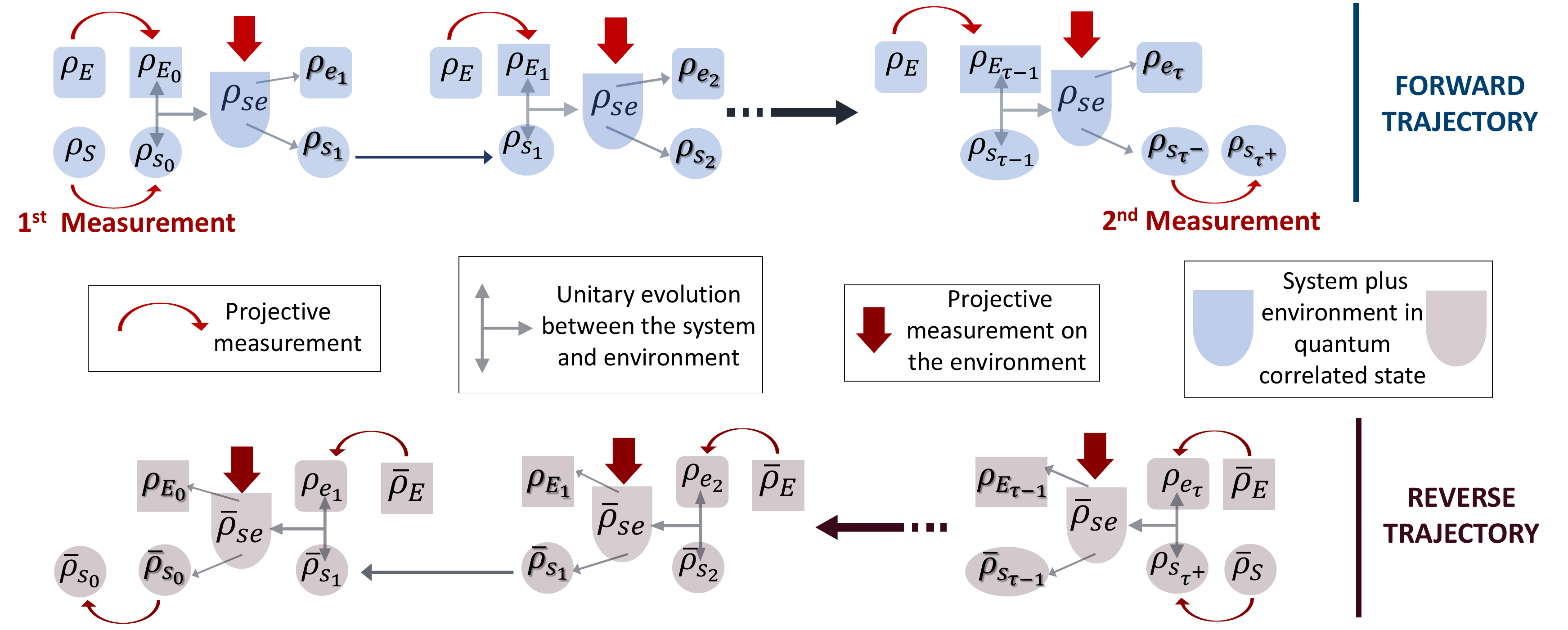}
\caption{Quantum trajectory model of a system interacting with an environment coupled to a bath \cite{Manzano2022}. The upper and lower panels illustrate the forward and reverse processes, respectively. From left to right: The system and environment are initially prepared in the states $\rho_s$ and $\rho_E$, respectively. As part of the TPM scheme, initial projective measurements are performed on both the system and the environment, projecting them onto the states $\rho_{s_0}$ and $\rho_{E_0}$, respectively. Starting from these projected states, the system and environment evolve unitarily for a time interval $dt$, resulting in a joint state $\rho_{se}$, which may contain quantum correlations between the system and environment. A subsequent projective measurement of the environment yields the state $\rho_{e_1}$, while the system collapses to the corresponding conditional state $\rho_{s_1}$. The environment is then freshly prepared in the state $\rho_{E_1}$, sampled from the initial environmental state $\rho_E$. The system, in its post-measurement state $\rho_{s_1}$, and the freshly prepared environment, in the state $\rho_{E_1}$, are again allowed to evolve unitarily for a time interval $dt$, followed by another projective measurement of the environment. This measurement produces a new conditional state $\rho_{s_2}$ of the system. The procedure is repeated until the final time $\tau^-$, immediately before the final projective measurement of the system required by the TPM scheme. This measurement projects the system onto the final state $\rho_{s_{\tau^+}}$. The resulting sequence of system states, $\rho_{s_0}, \rho_{s_1}, \ldots, \rho_{s_{\tau^+}}$, constitutes a complete forward quantum trajectory.
A fictitious reverse trajectory is constructed analogously, as illustrated in the lower panel. Its initial state is chosen to coincide with the final state of the forward process, namely, the system state $\rho_{s_{\tau^+}}$ and the corresponding environmental state $\rho_{e_\tau}$. The sequence of system states along the reverse trajectory is denoted by $\bar{\rho}_{s_0}, \bar{\rho}_{s_1}, \ldots, \bar{\rho}_{s_{\tau^+}}$. Notice that the sequence of projected environmental states is identical in the forward and reverse processes, whereas the corresponding system states need not be the same. In the absence of local coherent dynamics in the system, the forward and reverse system trajectories coincide. In contrast, when local coherent dynamics is present, the two trajectories generally differ.}
\label{fig:fig1}
\end{figure*}

We briefly discuss entropy production within the TPM scheme for a quantum system in the framework of quantum trajectory theory, where the system is subject to continuous measurement.

Consider a quantum system that continuously interacts with an environment, while the environment is coupled to a bath. 
The combined system and environment evolve unitarily over each time interval \(dt\), after which the environment is measured and the state of the system is updated based on the measurement outcome. 
The measurement outcome of the environment is determined by its initial distribution at each time interval, which is, in turn, determined by the bath with which it is in contact, as illustrated in Fig. \ref{fig:fig1}. 
By updating the state of the system according to the measurement outcomes obtained from the environment over a series of time intervals, we obtain a quantum trajectory of the system.
There are two main ways of obtaining, or unravelling, quantum trajectories: jump and diffusive trajectories. Jump trajectories consist of smooth, deterministic evolution interspersed with abrupt jumps. 
These include photodetection schemes, in which the state of the system is updated based on the detection of either a click or no click in the environment. 
The other type of unravelling, namely diffusive unravelling, involves continuously and weakly measuring the fluctuating signal from the environment. 
Examples include homodyne and heterodyne measurements. 
In this work, we consider jump trajectories.

Now, consider a projective measurement performed on the system at the initial time, \(t=0\), in an arbitrary basis of rank one, \(\Pi_i = \ket{\Psi_i}\bra{\Psi_i}\) (this is the state $\rho_{s_0}$ in the Fig.\ref{fig:fig1}). 
Following this measurement, the system evolves along a jump trajectory. 
The evolution is considered over \(N\) successive time intervals, each of duration \(dt\), resulting in a total evolution time \(\tau=Ndt\), where \(N\) denotes the total number of time intervals. 
At the end of the total evolution time, another projective measurement is performed on the system in a different arbitrary basis of rank one, \(\Pi_f = \ket{\Psi_f}\bra{\Psi_f}\) (this is the state $\rho_{s_{\tau^+}}$ in the Fig.\ref{fig:fig1}). 
The process of performing projective measurements on the system at the initial and final times of its evolution is known as the two-point measurement (TPM) scheme, which is commonly used to evaluate thermodynamic quantities of a fluctuating quantum system, as illustrated in Fig. \ref{fig:fig1}.
In a general TPM scheme, the initial and final measurement bases can be arbitrary.
In the special case of energy measurements, where the measured observables are the initial and final Hamiltonians, respectively, the measurement bases are given by the corresponding energy eigenbases.
It should be noted that the measurements of the environment are also projective and are performed at every time interval, including the initial and final times of the evolution.

Under this TPM scheme, the state of the system is updated as follows. The system initially starts in the state \(\Pi_i\). During the first time interval, if no jump occurs, the state of the system is updated to
\begin{equation}
    \rho(dt)=\frac{M_0\Pi_i M_0^\dagger}{\mathrm{Tr}(M_0\Pi_i M_0^\dagger)}.
\end{equation}
$M_0$ is the Krauss operator corresponding to no jump evolution of the system. On the other hand, if a jump of type \(k\) occurs (for example, an upward or downward jump), the state is updated to
\begin{equation}
    \rho(dt)=\frac{M_k\Pi_i M_k^\dagger}{\mathrm{Tr}(M_k\Pi_i M_k^\dagger)}.
\end{equation}
Here, the denominators correspond to the probabilities of obtaining the respective measurement outcomes, namely, no jump or a jump of type \(k\). $M_k$ is the Krauss operator of the jump update.

This state-update procedure continues throughout the evolution. At an arbitrary time \(t\), if no jump occurs during the preceding time interval, the state is updated according to
\begin{equation}
\rho(t)=
\frac{M_0\rho(t-dt)M_0^\dagger}
{\mathrm{Tr}[M_0\rho(t-dt)M_0^\dagger]}.
\end{equation}
Similarly, if a jump of type \(k\) occurs, the corresponding state update is given by
\begin{equation}
\rho(t)=
\frac{M_k\rho(t-dt)M_k^\dagger}
{\mathrm{Tr}[M_k\rho(t-dt)M_k^\dagger]}.
\end{equation}

At the final time, \(t=\tau\), a projective measurement is performed on the system in the basis \(\Pi_f\). The resulting post-measurement state is
\begin{equation}
\rho_f(\tau)=
\frac{\Pi_f\rho(\tau^-)\Pi_f}
{\mathrm{Tr}[\Pi_f\rho(\tau^-)\Pi_f]},
\end{equation}
where \(\rho(\tau^-)\) denotes the state immediately before the final projective measurement. Notice that this final measurement is performed directly on the system, or equivalently on a system observable, and does not arise from a measurement of the environment.

To illustrate the evolution, consider a sequence of state updates in which the system evolves under \(M_0\) from \(t=0\) to \(t=t_1\), followed by a jump of type \(k_1\) at \(t=t_1\), which updates the state according to \(M_{k_1}\). The system then evolves under \(M_0\) from \(t=t_1\) to \(t=t_2\), followed by another jump of type \(k_2\) at \(t=t_2\). This process continues until the final time \(\tau\).
The probability of obtaining this sequence of measurement outcomes, including the initial and final projective measurements, is given by

\begin{align}
\label{P_F}
P_F &= P_i~
\mathrm{Tr}(M_0\Pi_i M_0^\dagger)
\times \cdots
\times \mathrm{Tr}(M_0\rho(t_j-2dt)M_0^\dagger)
\nonumber\\
&\times \mathrm{Tr}(M_{k_j}\rho(t_j-dt)M_{k_j}^\dagger)
\times \mathrm{Tr}(M_0\rho(t_j)M_0^\dagger)
\times \cdots
\nonumber\\
&\times \mathrm{Tr}(M_0\rho(\tau-dt)M_0^\dagger)
\times \mathrm{Tr}[\Pi_f\rho(\tau^-)\Pi_f].
\end{align}

Here, \(i=1,2,3,\ldots,J\) labels the successive jump events, with \(t_i\) denoting the time of the \(i\)-th jump and \(k_i\) specifying its type. All intermediate density operators are normalized states conditioned on the measurement outcomes obtained up to the corresponding times. Furthermore, \(P_i\) denotes the probability of obtaining the initial measurement outcome \(i\).
In the limit \(dt\rightarrow 0\), the forward probability $P_F$ in Eq.~\eqref{P_F} can also be expressed as
\begin{equation}
\label{P_F}
    P_F = P_i\,\mathrm{Tr}(\Pi_f\mathcal{T}\Pi_i\mathcal{T}^\dagger),
\end{equation}
where
\begin{equation}
\begin{aligned}
\mathcal{T} ={}&
\mathbf{M}_0(\tau,t_J)M_{k_J}
\cdots
\mathbf{M}_0(t_{j+1},t_j)M_{k_j}
\\
&\times \mathbf{M}_0(t_j,t_{j-1})
\cdots
\mathbf{M}_0(t_2,t_1)M_{k_1}
\mathbf{M}_0(t_1,0)
\end{aligned}
\end{equation}
is the trajectory operator.
Here, \(\mathbf{M}_0(t_j,t_{j-1})\) denotes the no-jump evolution operator over the time interval from \(t_{j-1}\) to \(t_j\), corresponding to the repeated application of \(M_0\) during that interval. It is given by
\begin{equation}
\mathbf{M}_0(t_j,t_{j-1})
=
M_0^{n_j},
\qquad
n_j=\frac{t_j-t_{j-1}}{dt}.
\end{equation}
In particular, these operators represent the evolution generated by successive no-jump measurement outcomes between consecutive jump events and during the final no-jump interval.

We next define a fictitious reverse trajectory to quantify the irreversibility of the forward trajectory. This reverse trajectory consists of the same sequence of no-jump operators \(\tilde{M}_0\) and jump operators \(\tilde{M}_{k_i}\), but applied in the reverse order. The trajectory operator associated with this reverse process is given by

\begin{equation}
\begin{aligned}
    \tilde{\mathcal{T}} = {}&
\tilde{\mathbf{M}}_0(0,t_1)\tilde{M}_{k_1}\tilde{\mathbf{M}}_0(t_1,t_2)
\cdots
\tilde{\mathbf{M}}_0(t_{j-1},t_{j})\tilde{M}_{k_j}
\\
&\times \tilde{\mathbf{M}}_0(t_{j},t_{j+1})
\cdots
\tilde{M}_{k_J}
\tilde{\mathbf{M}}_0(t_J,\tau).
\end{aligned}
\end{equation}
The corresponding reverse trajectory probability is given by 
\begin{equation}
\label{P_R}
    P_R = P_f\,\mathrm{Tr}(\Theta_s\Pi_i\Theta_s^\dagger~\tilde{\mathcal{T}}~\Theta_s\Pi_f\Theta_s^\dagger~\tilde{\mathcal{T}}^\dagger),
\end{equation}
where \(P_f\) denotes the probability of selecting the state \(\Pi_f\) as the initial state of the reverse trajectory. Here, \(\Theta_s\) is the time-reversal operator acting on the system, which satisfies the properties
\(
\Theta_s\Theta_s^\dagger=\Theta_s^\dagger\Theta_s=I,
\qquad
\Theta_s i=-i\Theta_s.
\)
The forward and reverse Kraus operators satisfy the relations \cite{Manzano2022}

\begin{equation}
\label{DB}
    \Theta_s^\dagger \tilde{M}_l\Theta_s
    = e^{-s_l/2}M_l^\dagger, \qquad
    \Theta_s^\dagger \tilde{\mathcal{T}}\Theta_s
    = e^{-\sigma/2}\mathcal{T}^\dagger.
\end{equation}

Here, \(l=0,k_1,k_2,\ldots\), where \(l=0\) corresponds to a no-jump event, while \(l=k_1,k_2,\ldots\) labels the different types of jump events. The quantity \(s_l\) is defined as the entropy produced upon reversing the Kraus operator \(M_l\) in the reverse trajectory. When all the Kraus operators contributing to the complete trajectory are considered, the total entropy production accumulated along the trajectory is given by
\(
\sigma=\sum_l s_l
\). 
This entropy production arises from the repeated measurements of the environment and is therefore attributed to the entropy exchanged with the environment. In addition to this contribution, the system entropy production is determined by the probabilities \(P_i\) and \(P_f\) associated with the initial and final system states, respectively. It is given by \(\ln(P_i/P_f)\). Thus, the entropy contributions from both the system and the environment can be captured by the following definition of entropy production:

\begin{equation}
S = \ln\frac{P_F}{P_R}
= \ln\frac{P_i}{P_f}+\sigma.
\end{equation}

This expression is obtained by substituting the definitions of the forward and reverse trajectory probabilities given in Eqs. \eqref{P_F} and \eqref{P_R}, respectively.
The entropy production \(S\) quantifies the relative likelihood of the forward trajectory compared with that of the corresponding reverse trajectory. It is important to note that entropy can still be produced even when the reverse trajectory exactly retraces the forward trajectory. This nonzero entropy production gives rise to a thermodynamic arrow of time.
Furthermore, the entropy production \(S\) can take both positive and negative values. Therefore, either the forward or the reverse trajectory can be more probable than the other. In particular, \(S>0\) indicates that the forward trajectory is more probable than the reverse trajectory, whereas \(S<0\) indicates that the reverse trajectory is more probable than the forward trajectory.

Taking the ensemble average, the entropy production \(S\) satisfies the integral fluctuation theorem (IFT), i.e.,
\begin{equation}
    \label{IFT_SFull}
    \langle e^{-S}\rangle=\sum_{i,f,\gamma}P_R=1.
\end{equation}
This result holds provided that the completeness condition for the POVM,
\(
\sum_\gamma\tilde{\mathcal{T}}_\gamma^\dagger\tilde{\mathcal{T}}_\gamma = 1,
\)
is satisfied, which guarantees trace preservation of the reverse trajectory dynamics. Here, \(\gamma\) denotes an individual trajectory. In the next section, we will discuss the Lindblad case, for which this condition is satisfied.
Applying Jensen's inequality to Eq.~\eqref{IFT_SFull} yields a second-law-like inequality:
\begin{equation}
    \label{2nd law S}
    \langle S \rangle \geq 0.
\end{equation}
This implies that, although there can be individual reverse trajectories that are more probable than their corresponding forward trajectories, the forward trajectories are, on average, more probable.

\subsection{Effects of Quantum Coherence on TPM Entropy}
\label{sec:TPM effects on entropy in coherence process}
We discuss the effects of the TPM scheme when the system is in a coherent or an incoherent state.

The two projective measurements performed on the system, one at the beginning and the other at the end of the process, can destroy quantum coherence at two distinct stages of the evolution. For example, when the system is initially prepared in a state that is coherent in the energy eigenbasis, the first projective measurement in that basis projects the state onto one of its energy eigenstates, \(\Pi_i\), thereby eliminating the initial energy-basis coherence. Starting from this projected state, the system may develop coherence in its initial measurement basis during subsequent evolution. Moreover, even in the absence of coherence generation during the evolution, the evolved state may possess coherence in the final measurement basis if the initial and final measurement bases differ. In either case, the final projective measurement in the basis \(\{\Pi_f\}\) destroys the coherence between distinct measurement eigenspaces. 
A similar argument applies to the reverse process, in which coherence is likewise destroyed by the corresponding projective measurements.
However, in the definition of the TPM entropy \(S\), the trace term only captures the \(\Pi_f\) component of the evolved density matrix, such that the corresponding trace contributions cancel between the numerator and denominator, leaving no trace of coherence in the TPM entropy. To see this explicitly, we decompose the entropy \(S\) as follows:
\begin{equation}
\label{S_decompose}
S = \ln\frac{P_F}{P_R}
= \ln\frac{e^\sigma P_i}{P_f}
+\ln\frac{
\mathrm{Tr}(\Pi_f\mathcal{T}\Pi_i\mathcal{T}^\dagger)
}{
\mathrm{Tr}(\Pi_i\mathcal{T}^\dagger\Pi_f\mathcal{T})
}.
\end{equation}
Here, we have used the relation given in Eq.~\eqref{DB}. We observe that
\(
\mathrm{Tr}(\Pi_f\mathcal{T}\Pi_i\mathcal{T}^\dagger)
=
\mathrm{Tr}(\Pi_i\mathcal{T}^\dagger\Pi_f\mathcal{T}),
\)
and hence the last term in the entropy decomposition vanishes. This equality follows from the cyclic property of the trace. Physically, in the TPM scheme, only the \(\Pi_f\) component is tracked in the forward trajectory, and equivalently, only the corresponding \(\Pi_f\) component is tracked in the reverse trajectory. Since these two components are equivalent they cancel out.

Because of the final projective measurement in the TPM scheme, performed in the \(\Theta_s\Pi_i\Theta_s^\dagger\) basis, the normalized state of the system in the fictitious reverse trajectory always traces back to the initial state of the forward process, \(\Pi_i\). Notice that, despite the system returning to its initial state in the reverse process, entropy is still produced due to the contributions from \(P_i\), \(P_f\), and \(\sigma\).
If the final projective measurement is not performed in the reverse process, the normalized state of the system does not necessarily return to the initial state of the forward process when it undergoes coherent evolution. 
In contrast, when the system evolves without generating coherence, which occurs when the initial and final projective measurement bases coincide with the basis in which the no-jump Kraus operator \(M_0\) is diagonal, the normalized state of the system along the reverse trajectory always returns to its initial state in the forward process.
Therefore, even without the final projective measurement, the system returns to the initial state \(\Pi_i\). Consequently, in this case, the entropy production is simply given by
$
S=\ln\left(\frac{e^\sigma P_i}{P_f}\right).
$

To quantify the entropy production arising from the inability of the reverse trajectory to return to the initial state of the forward process in the presence of coherent evolution, we define the following coherence entropy (CE) production:
\begin{equation}
    \label{S_c}
    S_c = \ln\frac{P_F}{P_{R_c}}
    = \ln\frac{e^\sigma P_i}{P_f}
    +\ln\frac{
    \mathrm{Tr}(\Pi_f\mathcal{T}\Pi_i\mathcal{T}^\dagger)
    }{
    \mathrm{Tr}(\Pi_i^c\mathcal{T}^\dagger\Pi_f\mathcal{T})
    },
\end{equation}
where
\begin{align} 
\label{P_Rc}
P_{R_c}
&=P_f~\mathrm{Tr}(\Theta_s\Pi_i^c\Theta_s^\dagger~
\tilde{\mathcal{T}}~\Theta_s\Pi_f\Theta_s^\dagger~
\tilde{\mathcal{T}}^\dagger) \nonumber\\
&=e^{-\sigma}P_f~
\mathrm{Tr}(\Pi_i^c\mathcal{T}^\dagger\Pi_f\mathcal{T})
\end{align}
is the probability of the reverse trajectory, in which the final projective measurement is performed in the basis that diagonalizes the operator
\begin{equation}
\ket{\Psi}\bra{\Psi}
=\mathcal{T}^\dagger\Pi_f\mathcal{T}.
\end{equation}
The corresponding projector is given by
\begin{equation}
\Pi_i^c =
\frac{\ket{\Psi}\bra{\Psi}}
{\mathrm{Tr}(\ket{\Psi}\bra{\Psi})}.
\end{equation}

Equation \eqref{S_c} can also be expressed as
\begin{equation}
    \label{S_c_decomposed}
    S_c=S+\ln\Delta,
\end{equation}
where
\begin{equation}
\label{Delta}
\Delta=
\frac{
    \mathrm{Tr}(\Pi_f\mathcal{T}\Pi_i\mathcal{T}^\dagger)
    }{
    \mathrm{Tr}(\Pi_i^c\mathcal{T}^\dagger\Pi_f\mathcal{T})
    }
=
\frac{
    \mathrm{Tr}(\Pi_f\mathcal{T}\Pi_i\mathcal{T}^\dagger)
    }{
    \mathrm{Tr}(\ket{\Psi}\bra{\Psi})
    }.
\end{equation}

In the absence of coherent evolution, \(\Pi_i^c=\Pi_i\) (\(\Delta=1\)), and the CE production \(S_c\) reduces to the TPM entropy production \(S\), i.e., \(S_c=S\).
In the Appendix, we show that
$
\Delta=\frac{\mathrm{Tr}(\Pi_i\ket{\Psi}\bra{\Psi})}
{\mathrm{Tr}(\ket{\Psi}\bra{\Psi})},
$
i.e., \(\Delta\) represents the \(\Theta_s\Pi_i\Theta_s^\dagger\) component of the normalized final state of the reverse trajectory. $\Delta$ is bounded from above by unity and is strictly positive (refer section \ref{sec:Application to two level system under Lindblad dynamic} for example).
Since \(\Delta\) is strictly positive, the CE production \(S_c\) satisfies the absolute continuity condition. In other words, every trajectory that has a nonzero probability in the forward process has a corresponding reverse trajectory with nonzero probability in the reverse process.
Furthermore, although \(\Delta\) quantifies the system's inability to return to its initial state in the presence of coherence, it is independent of the reverse trajectories and can be evaluated solely from the forward trajectories.


\subsection{Integral Fluctuation Theorem for the CE $S_c$}

The integral fluctuation theorem (IFT) for the CE \(S_c\) is given by
\begin{equation}
\label{IFT_S}
\langle e^{-S_c}\rangle
= \sum_{i,f,\gamma} P_{R_c}
= \sum_{i,f,\gamma} P_f
\mathrm{Tr}\left(
\tilde{\mathcal{T}}_\gamma
\Theta_s\Pi_f\Theta_s^\dagger
\tilde{\mathcal{T}}_\gamma^\dagger
\right)
= N.
\end{equation}
Here, \(N\) denotes the number of elements in the support of the initial state of the system. For example, in a two-level system initially prepared in a thermal canonical state, the support consists of two states, \(\ket{e}\) and \(\ket{g}\), and hence \(N=2\).
In deriving Eq.~\eqref{IFT_S}, we have used the relation
\begin{equation}
\Theta_s\Pi_i^c\Theta_s^\dagger =
\frac{
\tilde{\mathcal{T}}_\gamma\Theta_s\Pi_f\Theta_s^\dagger
\tilde{\mathcal{T}}^\dagger_\gamma
}{
\mathrm{Tr}\left(
\tilde{\mathcal{T}}_\gamma\Theta_s\Pi_f\Theta_s^\dagger
\tilde{\mathcal{T}}^\dagger_\gamma
\right)
}.
\end{equation}
The IFT for the CE given in Eq.~\eqref{IFT_S} is analogous to the one studied in \cite{Leggio2013}. However, in our case, the right-hand side of the equation is a constant \(N\), whereas in \cite{Leggio2013}, it depends on the system and bath parameters. This difference arises because we consider the TPM scheme, which destroys coherence in the forward process, whereas in \cite{Leggio2013}, coherence is retained in both the forward and reverse processes.
Applying Jensen's inequality, we obtain
\begin{equation}
\label{J_inequality_S_c}
\langle S_c+\ln N\rangle
=\langle S\rangle+\langle\ln(N\Delta)\rangle
\geq 0.
\end{equation}
Furthermore, the quantity \(\ln(N\Delta)\) satisfies an IFT, given by
\begin{equation}
\label{IFT_Delta}
\left\langle e^{-\ln(N\Delta)}\right\rangle
=\frac{1}{N}\sum_{i,f,\gamma}P_i
\mathrm{Tr}\left(
\mathcal{T}_\gamma^\dagger
\Pi_f\mathcal{T}_\gamma
\right)
=1.
\end{equation}
Here, we have assumed that the number of elements in the support, \(N\), is equal to the dimension of the system's Hilbert space, i.e., \(\mathrm{Tr}(\mathrm{I})=N\).
Combining the results in Eqs.~\eqref{J_inequality_S_c} and \eqref{IFT_Delta}, we obtain an upper bound on the TPM entropy:
\begin{equation}
\label{S_upper bound}
\langle S\rangle \leq \langle S_c+\ln N\rangle.
\end{equation}
This inequality indicates that the CE provides an upper bound on the TPM entropy. Physically, this bound arises from the inability of the system to return to its initial state under the reverse process due to the presence of coherence in its evolution.
In the absence of coherent evolution, \(S_c=S\), and the usual IFT given in Eq.~\eqref{IFT_SFull} is recovered.

We now consider a particular case in which the initial state of the system is prepared in a pure state, say \(\Pi_g\). In this case, the number of elements in the support of the initial state is \(N=1\), which is generally different from the dimension of the system's Hilbert space. Before analyzing the CE for this case, we first consider the usual TPM entropy, which we denote by \(S_g=\ln\frac{e^\sigma}{P_f}\). The corresponding IFT is then given by
\begin{equation}
\label{IFT_S_pure}
\langle e^{-S_g}\rangle=\sum_{f,\gamma}P_R=\zeta,
\end{equation}
where
\begin{equation}
\label{zeta}
\zeta=\mathrm{Tr}\left[
\Theta_s\Pi_g\Theta_s^\dagger
\sum_{f,\gamma}
\left(
\tilde{\mathcal{T}}_\gamma
\Theta_s P_f\Pi_f\Theta_s^\dagger
\tilde{\mathcal{T}}_\gamma^\dagger
\right)
\right]
\end{equation}
represents the weight of the forward initial state, \(\Pi_g\), in the ensemble-averaged final state of the reverse process. The quantity \(\zeta\) satisfies \(0<\zeta< 1\). We illustrate this result with an example involving Lindblad dynamics in the following section.
The IFT is modified due to absolute irreversibility, which arises when a reverse trajectory has no corresponding forward trajectory. The result obtained in Eq.~\eqref{IFT_S_pure} is analogous to that derived in \cite{Manikandan2019}, with the distinction that here the quantum jump process and the TPM scheme are considered.
From Eq.~\eqref{IFT_S_pure}, we obtain the lower bound of $S_g$ as 
\begin{equation}
    \label{bound S_g zeta}
    \langle S_g\rangle\ge -\ln\zeta
\end{equation}

In contrast, for an initially pure state \(\Pi_g\), the coherence entropy (CE) satisfies the integral fluctuation theorem (IFT):
\begin{equation}
    \label{IFT_Sc_g}
    \left\langle e^{-S_{cg}}\right\rangle
    =\sum_{f,\gamma}P_{R_c}=1.
\end{equation}
Since \(S_{cg}=S_g+\ln\Delta\), applying Jensen's inequality yields
\begin{equation}
    \label{Jansen S_cg}
    \langle S_g\rangle\geq-\langle\ln\Delta\rangle.
\end{equation}
This provides a new lower bound on the TPM entropy \(\langle S_g\rangle\), different from the bound \(\zeta\). Furthermore, for pure initial state where \(N=1\), we obtain
\begin{equation}
    \label{IFT_Delta_g}
    \left\langle e^{-\ln\Delta}\right\rangle
    =\sum_{f,\gamma}
    \mathrm{Tr}\left(
        \mathcal{T}_\gamma^\dagger
        \Pi_f\mathcal{T}_\gamma
    \right)
    =\mathrm{Tr}(I).
\end{equation}
Applying Jensen's inequality once again gives
\begin{equation}
    \langle\ln\Delta\rangle
    \geq-\ln\big(\mathrm{Tr}(I)\big).
\end{equation}
Consequently, the correction term \(-\langle\ln\Delta\rangle\) appearing in the lower bound on the TPM entropy is bounded from above by the logarithm of the Hilbert-space dimension. In particular, for a \(d\)-dimensional system,
\begin{equation}
    0\le-\langle\ln\Delta\rangle\leq\ln d,
\end{equation}
where the lower inequality follows from \(0<\Delta<1\).
The explicit expressions for the two lower bounds on $S_g$ are given by
\begin{equation}
\begin{aligned}
    -\ln\zeta
    =-\ln\Bigg(
    \sum_{f,\gamma}
    &\mathrm{Tr}\left(
    \Pi_f\mathcal{T}_\gamma\Pi_g
    \mathcal{T}_\gamma^\dagger
    \right)\\
    &\times
    \frac{
    P_f\mathrm{Tr}\left(
    \Theta_s\Pi_g\Theta_s^\dagger
    \tilde{\mathcal{T}}_\gamma
    \Theta_s\Pi_f\Theta_s^\dagger
    \tilde{\mathcal{T}}_\gamma^\dagger
    \right)
    }{
    \mathrm{Tr}\left(
    \Pi_f\mathcal{T}_\gamma\Pi_g
    \mathcal{T}_\gamma^\dagger
    \right)
    }
    \Bigg),
\end{aligned}
\end{equation}
and
\begin{equation}
    -\langle\ln\Delta\rangle
    =
    -\sum_{f,\gamma}
    \mathrm{Tr}\left(
    \Pi_f\mathcal{T}_\gamma\Pi_g
    \mathcal{T}_\gamma^\dagger
    \right)
    \ln\left[
    \frac{
    \mathrm{Tr}\left(
    \Pi_f\mathcal{T}_\gamma\Pi_g
    \mathcal{T}_\gamma^\dagger
    \right)
    }{
    \mathrm{Tr}\left(
    \Pi_i^c\mathcal{T}_\gamma^\dagger
    \Pi_f\mathcal{T}_\gamma
    \right)
    }
    \right].
\end{equation}
Notice that the bound $-\ln\zeta$ explicitly depends on the reverse dynamics through the reverse trajectory operators and quantities such as $P_f$ and $e^{-\sigma}$. In contrast, the bound $-\langle\ln\Delta\rangle$ depends only on the forward dynamics. Thus, the former incorporates the reverse dynamics explicitly, whereas the latter can be evaluated entirely from the forward trajectories. 
In fact, as we demonstrate in the following section, the value of \(\Delta\), and hence the bound \(-\langle\ln\Delta\rangle\), can be evaluated using only the information about the first jump in the forward process.

The integral fluctuation theorem (IFT) for the CE \(S_{cg}\) is fundamentally different from simply redefining \(S_g\) as \(S_g+\ln\zeta\) and asserting that the resulting quantity satisfies an IFT. This distinction arises because \(\zeta\) is a constant that is identical for every trajectory, whereas the additional term \(\ln\Delta\) in \(S_{cg}\) is a fluctuating quantity defined for each trajectory and has a specific physical meaning associated with the coherence in the system's evolution. In particular, the IFT for \(S_{cg}\) does not generally follow from the product of the separate averages:
\begin{equation}
1=\left\langle e^{-S_{cg}}\right\rangle
\neq
\left\langle e^{-S_g}\right\rangle
\left\langle e^{-\ln\Delta}\right\rangle.
\end{equation}
In contrast, since \(\zeta\) is trajectory independent, we have
\[
\begin{aligned}
\left\langle e^{-S_g-\ln\zeta}\right\rangle
&=e^{-\ln\zeta}\left\langle e^{-S_g}\right\rangle\\
&=\frac{1}{\zeta}\left\langle e^{-S_g}\right\rangle
=1,
\end{aligned}
\]
where we have used \(\langle e^{-S_g}\rangle=\zeta\). Thus, shifting \(S_g\) by the constant \(\ln\zeta\) yields a normalized IFT, but it does not capture the trajectory-dependent contribution of coherence represented by \(\ln\Delta\).

The CE can be decomposed into two contributions: one associated with the system and the other with its interaction with the environment. Specifically,
\begin{equation}
\label{S_c decompose}
S_c=\Delta S-\frac{Q}{K_BT},
\end{equation}
where \(-Q/K_BT=\sigma\) represents the entropy contribution associated with heat exchange $Q$ with the environment, and
\begin{equation}
\Delta S=\ln\frac{P_i}{P_f}+\ln\Delta
\end{equation}
represents the entropy change of the system, including the contribution from coherence. Using the first law, \(W=\Delta E-Q\), we can express the CE as
\begin{equation}
S_c=\beta(W-\Delta F),
\end{equation}
where (W) is the work performed on the system, \(\Delta E=E_f-E_i\) is the change in the system's energy between the initial and final measurements, and \(\beta=1/(k_{\mathrm B}T)\) is the inverse temperature of the environment. The free-energy difference is given by
\begin{equation}
\Delta F=\Delta F_{\mathrm{TPM}}-K_BT\ln\Delta
\end{equation}
and
\begin{equation}
\Delta F_{\mathrm{TPM}}
=\Delta E-T\ln\frac{P_i}{P_f}
\end{equation}
is the TPM free-energy difference. 
Thus, the contribution from coherence can be interpreted as a modification of the free-energy difference.

The upper bound in Eq.~\eqref{S_upper bound} and the lower bound in Eq.~\eqref{Jansen S_cg} can then be expressed as
\begin{equation}
\label{2nd law bound up}
\beta\langle W\rangle
\leq
\beta\langle \Delta F_{\mathrm{TPM}}\rangle
+\langle S_c+\ln N\rangle,
\end{equation}
and
\begin{equation}
\label{2nd law bound low}
\beta\langle W_g\rangle
\geq
\beta\langle \Delta F_{\mathrm{TPM}_g}\rangle
-\langle\ln\Delta\rangle.
\end{equation}
Here, \(W_g\) and \(\Delta F_{\mathrm{TPM}_g}\) denote the work and TPM free-energy difference, respectively, for the forward process starting from the pure initial state \(\Pi_g\).

\section{Application to a Two-Level System under Lindblad Dynamics}
\label{sec:Application to two level system under Lindblad dynamic}

We apply the CE to a two-level quantum system whose average dynamics is governed by the Lindblad master equation. We assume that the environment interacting with the two-level system is coupled to a thermal bath. The stochastic evolution of the system is described by the Kraus operators
\begin{equation}
    \label{K0}
    M_0 = I-i\,dtH-\frac{dt}{2}\sum_{k=+,-}L_k^\dagger L_k
\end{equation}
for the no-jump evolution, and
\begin{equation}
    \label{K_k}
    M_k = L_k\sqrt{dt}
\end{equation}
for the jump processes, where $L_k=\sigma_k\sqrt{\Gamma_k}$ and
$H=\hbar\omega|e\rangle\langle e|+\hbar\epsilon(e^{-i\omega t}\sigma_++e^{i\omega t}\sigma_-)$ is the Hamiltonian of the two-level system driven resonantly at its transition frequency $\omega$, with driving strength $\epsilon$, which is zero at (t=0).. For an environment coupled to a
thermal bath at temperature $T$, the transition rates are given by
\begin{equation}
\label{Rates}
    \Gamma_-=\gamma(\bar{n}+1),\qquad
    \Gamma_+=\gamma\bar{n},
\end{equation}
where $\bar{n}=(e^{\hbar\omega/K_BT}-1)^{-1}$ is the mean thermal occupation
number of the bath. For the Lindblad dynamics, the jump operators
satisfy the detailed balance relation
\begin{equation}
    L_-=L_+^\dagger
    e^{-\frac{1}{2}\ln(\Gamma_+/\Gamma_-)}
    =L_+^\dagger e^{-\hbar\omega/(2K_BT)},
\end{equation}
which follows from the relation between the transition rates given
in Eq.~\eqref{Rates}
Therefore, the entropy contribution associated with an upward or downward jump is given by
\( s=\pm\hbar\omega/K_BT,\) and the total entropy production along a quantum trajectory is \( \sigma=(N_--N_+)\frac{\hbar\omega}{K_BT},\) where $N_+$ and $N_-$ denote the number of upward and downward jumps, respectively. Note that there is no exchange of entropy with the environment in the no jump case, i.e., $s_0=0$.

\begin{figure}[t]
    \centering
    \includegraphics[width=0.49\linewidth]{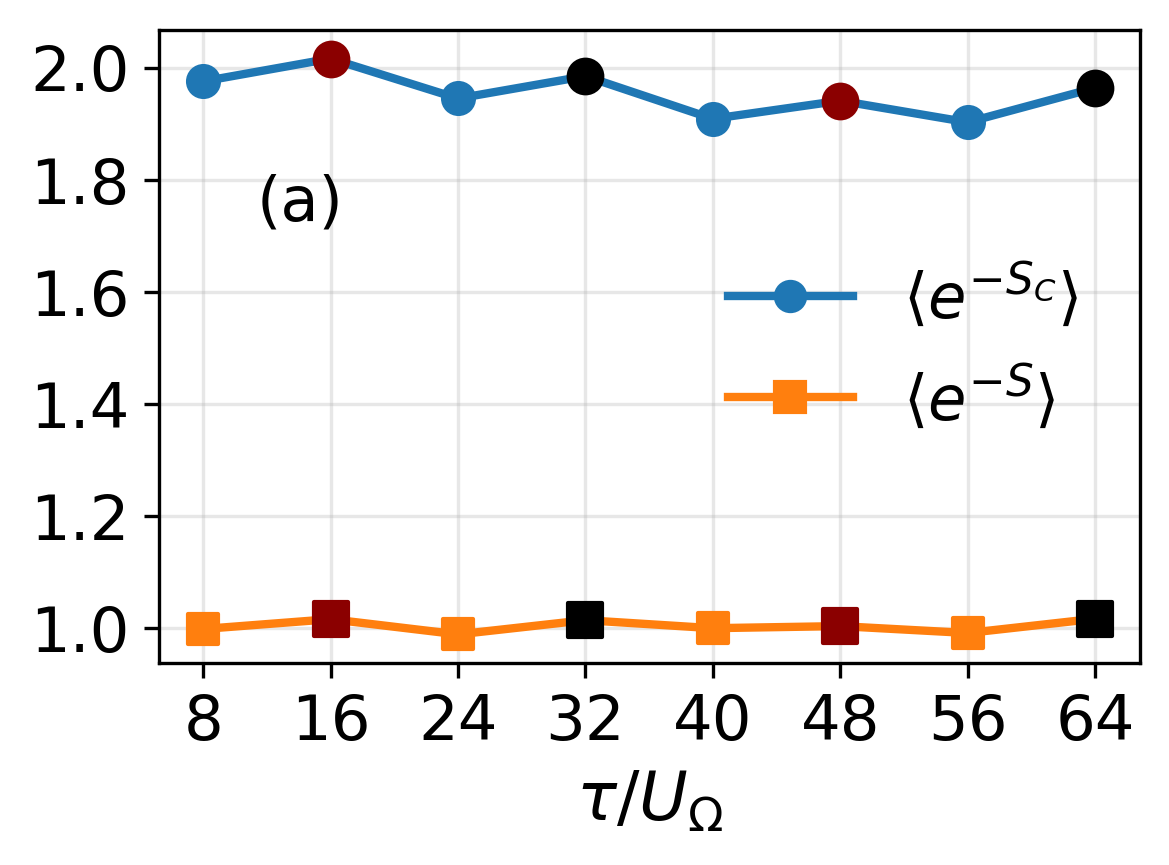}
    \includegraphics[width=0.49\linewidth]{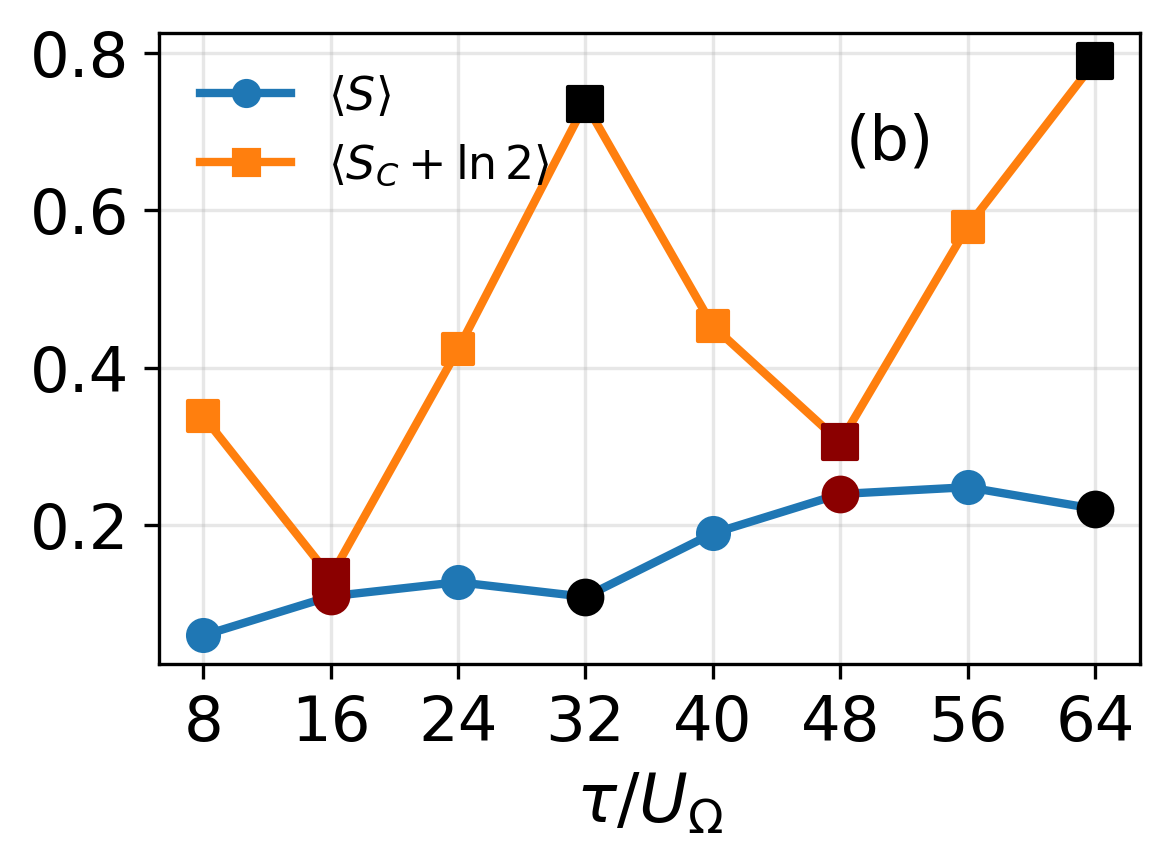}
    \caption{Fluctuation relations for the two-level system initially prepared in a thermal state. (a) Integral fluctuation relations for the CE $S_c$ and the TPM entropy $S$ as functions of the final measurement time $\tau/U_\Omega$. (b) Ensemble-averaged TPM entropy $\langle S\rangle$ and its upper bound imposed by the CE. The brown circle and square markers indicate the times at which the system exhibits maximum coherence, while the black circle and square markers correspond to the final times at which the system exhibits relatively low coherence in the initial basis $\Pi_i$. Parameters: $\omega=4.91\,U_\Omega$, where $U_\Omega$ sets the frequency scale (e.g., $U_\Omega=1~\mathrm{GHz}$); $k_B T_s=k_B T=\hbar\omega$, $\gamma=0.001\omega$, and $\epsilon=0.01\omega$.}
    \label{Fig: Thermal_fluc}
\end{figure}

Consider the initial state of the two-level system, before the application of the drive, to be a thermal mixed state given by $\rho_i=(P_e|e\rangle\langle e|+P_g|g\rangle\langle g|)$. Here, $P_e=e^{-\beta_s\hbar\omega}/Z$ and $P_g=1/Z$ are the unnormalized Boltzmann weights, where $Z=1+e^{-\beta_s\hbar\omega}$, $\beta_s=1/(k_B T_s)$, and $T_s$ denotes the temperature of the bath with which the system is initially in thermal equilibrium. The support of the initial state has dimension $N=2$, which is equal to the Hilbert-space dimension of the two-level system. To implement the TPM scheme, we first perform a projective measurement in the eigenbasis of the system Hamiltonian before the drive is applied, namely, $\Pi_i=\{|e\rangle\langle e|,|g\rangle\langle g|\}$. Since the initial state commutes with the measurement projectors, this measurement does not disturb the system state. The system is then allowed to evolve coherently under the applied drive until time $\tau$. At $t=\tau$, a final projective measurement is performed in the same basis as the initial measurement, i.e., $\Pi_f=\Pi_i$. The final measurement outcomes are sampled from the ensemble-averaged state at time $\tau$, with the corresponding probability given by $P_f=\operatorname{Tr}[\Pi_f\mathcal{E}(\Pi_i)]$, where $\mathcal{E}(\Pi_i)=\sum_{i,f,\gamma}\mathcal{T}_\gamma\Pi_i \mathcal{T}^\dagger_\gamma$ denotes the ensemble-averaged evolution. In Fig.~\ref{Fig: Thermal_fluc}, we plot the integral fluctuation theorem (IFT) for the CE $S_c$, which we observe satisfies the relation given in Eq.~\eqref{IFT_S}, namely, $\langle e^{-S_c}\rangle=2$. We also plot the upper bound $\langle S_{sc}\rangle+\ln 2$, together with the average TPM entropy $\langle S\rangle$, to compare their behavior. 

\begin{figure}[t]
    \centering
    \includegraphics[width=0.49\linewidth]{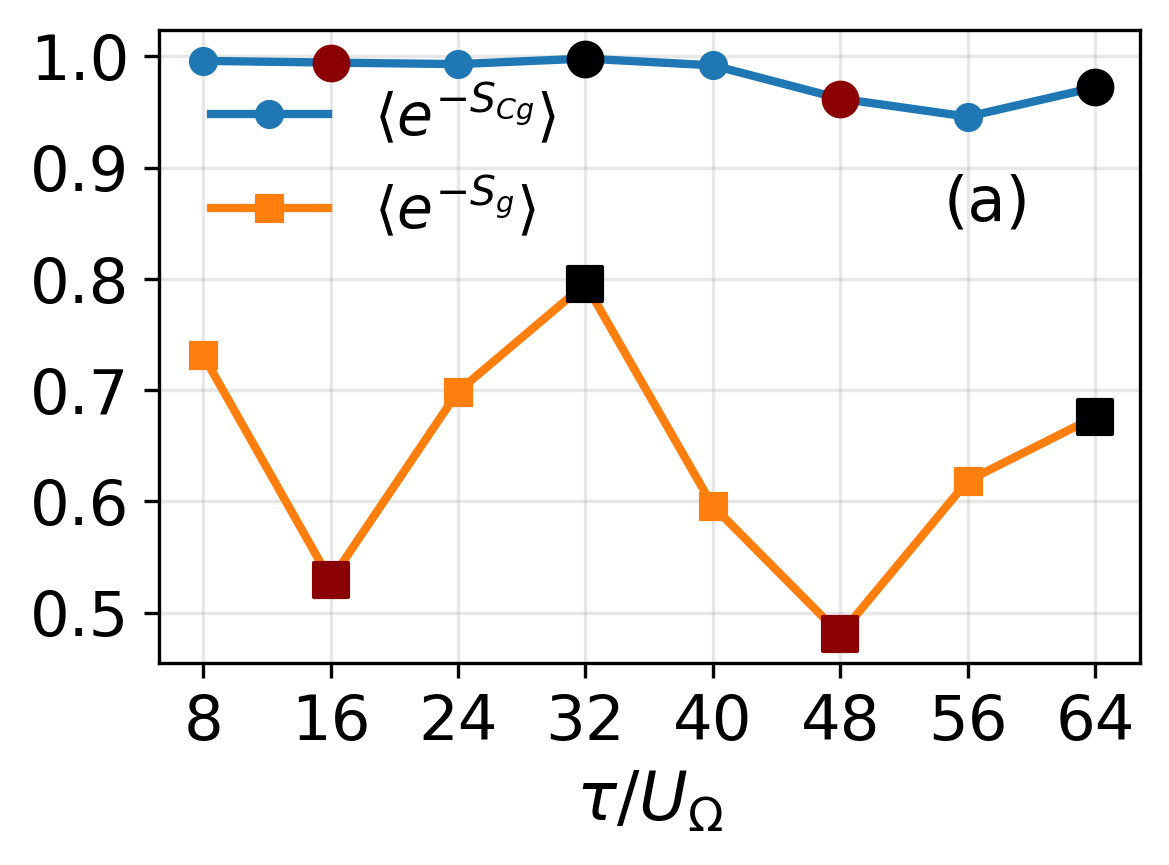}
    \includegraphics[width=0.49\linewidth]{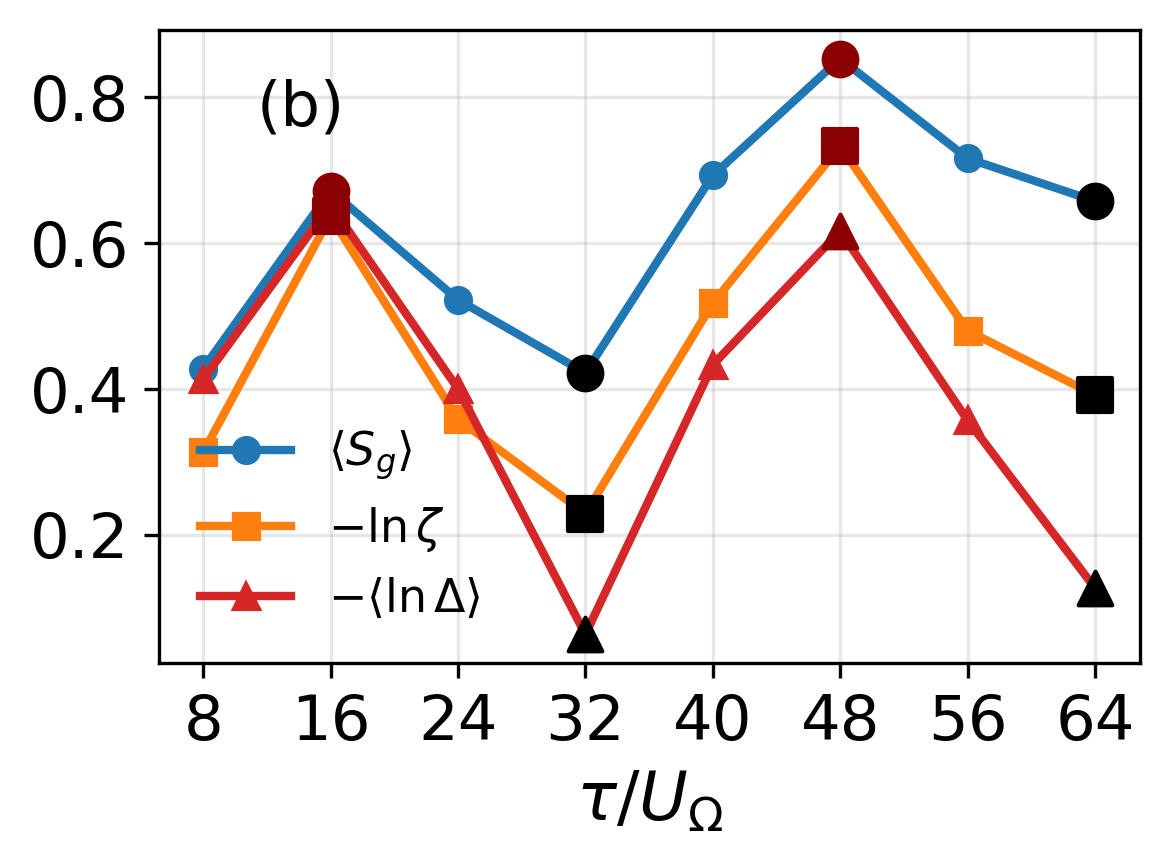}
    \includegraphics[width=0.49\linewidth]{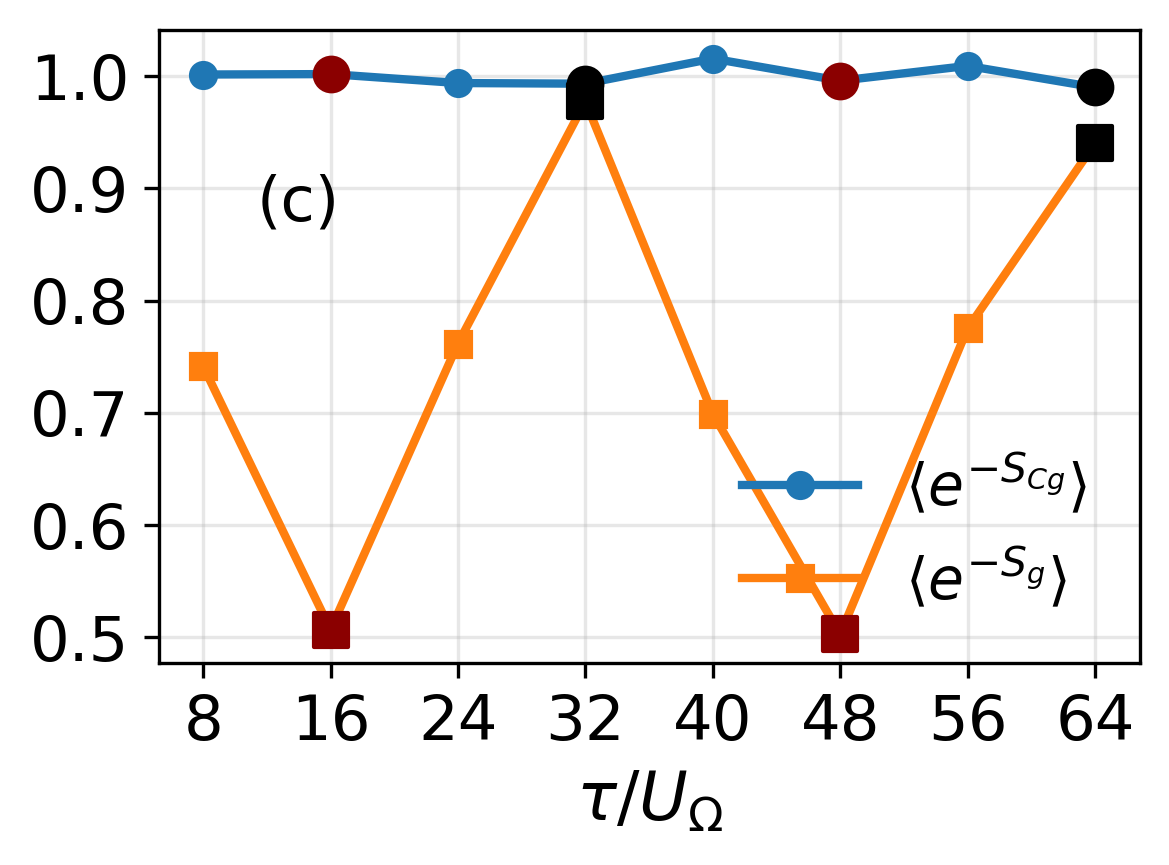}
    \includegraphics[width=0.49\linewidth]{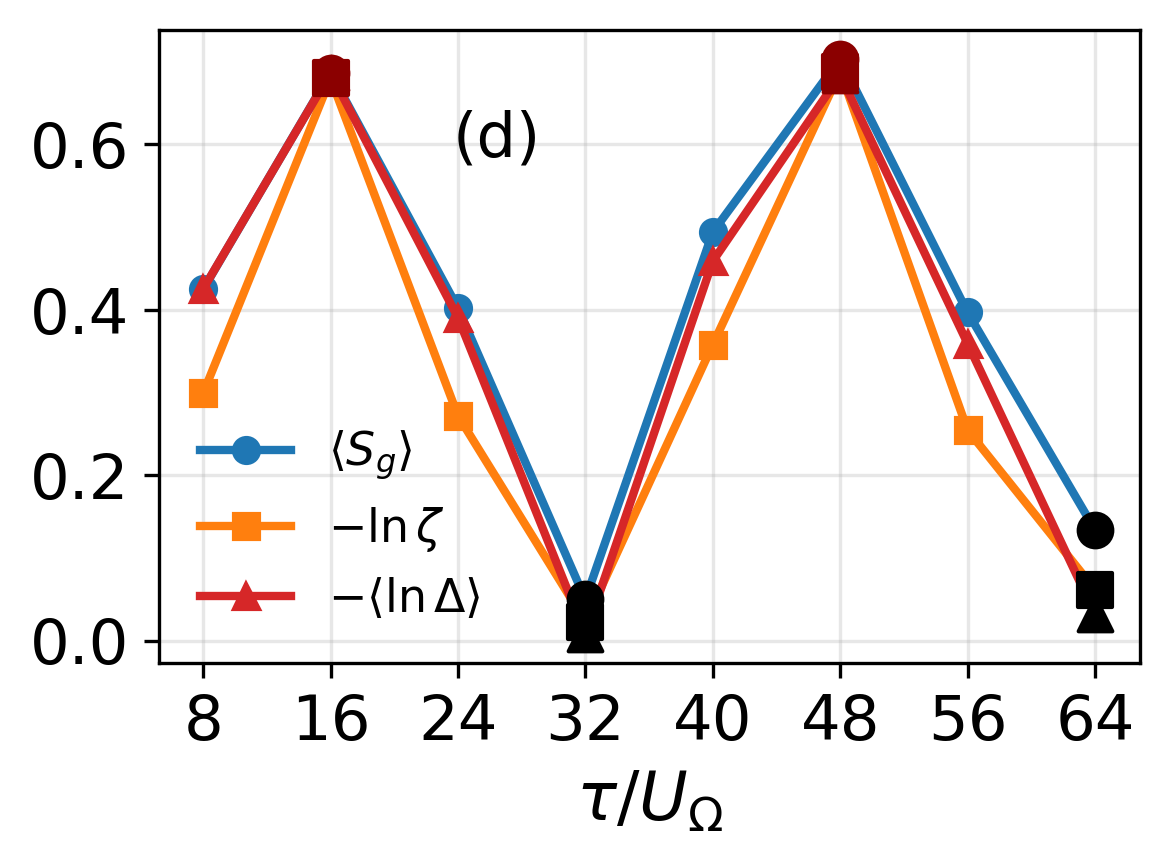}
    \caption{Fluctuation relations for the two-level system initially prepared in a pure state. (a) Integral fluctuation relations for the CE $S_{cg}$ and the TPM entropy $S_g$ as functions of the final measurement time $\tau/U_\Omega$ for $\gamma=0.001\omega$. A similar plot for $\gamma=0.0001\omega$ is shown in (c). (b) Ensemble-averaged TPM entropy $\langle S_g\rangle$ and its two lower bounds, $-\ln\zeta$ and $-\langle\ln\Delta\rangle$, for $\gamma=0.001\omega$. A similar plot for $\gamma=0.0001\omega$ is shown in (d).
    As discussed in the text, the CE satisfies the integral fluctuation theorem, whereas the TPM entropy exhibits absolute irreversibility. For smaller values of $\gamma$ and $\tau$, the bound $-\langle\ln\Delta\rangle$ is tighter than $-\ln\zeta$. The brown circle and square markers indicate the times at which the system exhibits maximum coherence, whereas the black circle and square markers correspond to final times at which the system exhibits relatively low coherence.
    Parameters: The parameters are the same as those in Fig. \ref{Fig: Thermal_fluc}}
    \label{Fig: Pure_fluc}
\end{figure}

Next, we consider the case in which the system is initially prepared in a pure state. 
Specifically, we take the initial state to be $|g\rangle$. Consequently, the first projective measurement in the TPM scheme always prepares the system in the state corresponding to $\Pi_g=|g\rangle\langle g|$. 
The system is then driven and allowed to evolve coherently until time $\tau$, after which a final projective measurement is performed in the basis $\Pi_f=\{|e\rangle\langle e|,|g\rangle\langle g|\}$. 
In Fig.~\ref{Fig: Pure_fluc}, we plot the integral fluctuation theorem (IFT) for the CE and observe that the IFT is satisfied. 
We also plot the lower bounds, $-\ln\zeta$ and $-\langle\ln\Delta\rangle$, and compare them with the average TPM entropy, $\langle S_g\rangle$, for two different values of $\gamma$. 
We observe that, for smaller values of $\gamma$ and $\tau$, the bound incorporating the coherence correction, $-\langle\ln\Delta\rangle$, is tighter than the bound without the correction, $-\ln\zeta$. 
However, as $\gamma$ and $\tau$ increase, the bound without the coherence correction becomes progressively tighter. This behavior can be attributed to the increase in the number of quantum jumps with increasing $\gamma$ and $\tau$. 
Consequently, the contribution of the entropy factor $e^{-\sigma}$ and the final-state probability $P_f$ becomes more significant, leading to an increase in $-\ln\zeta$.

\begin{figure}[t]
\label{Single_traj_coherence}
    \centering
    \includegraphics[width=0.49\linewidth]{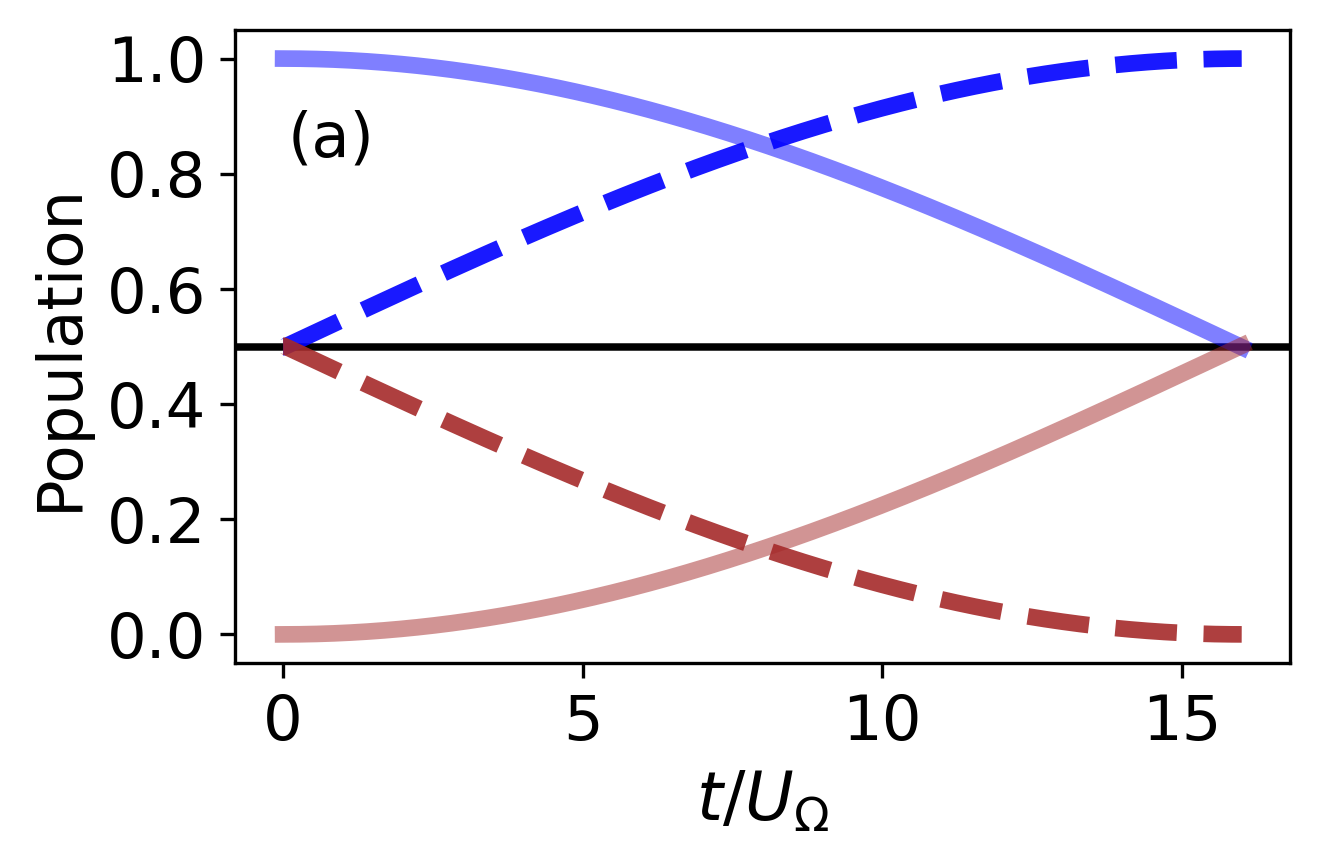}
    \includegraphics[width=0.49\linewidth]{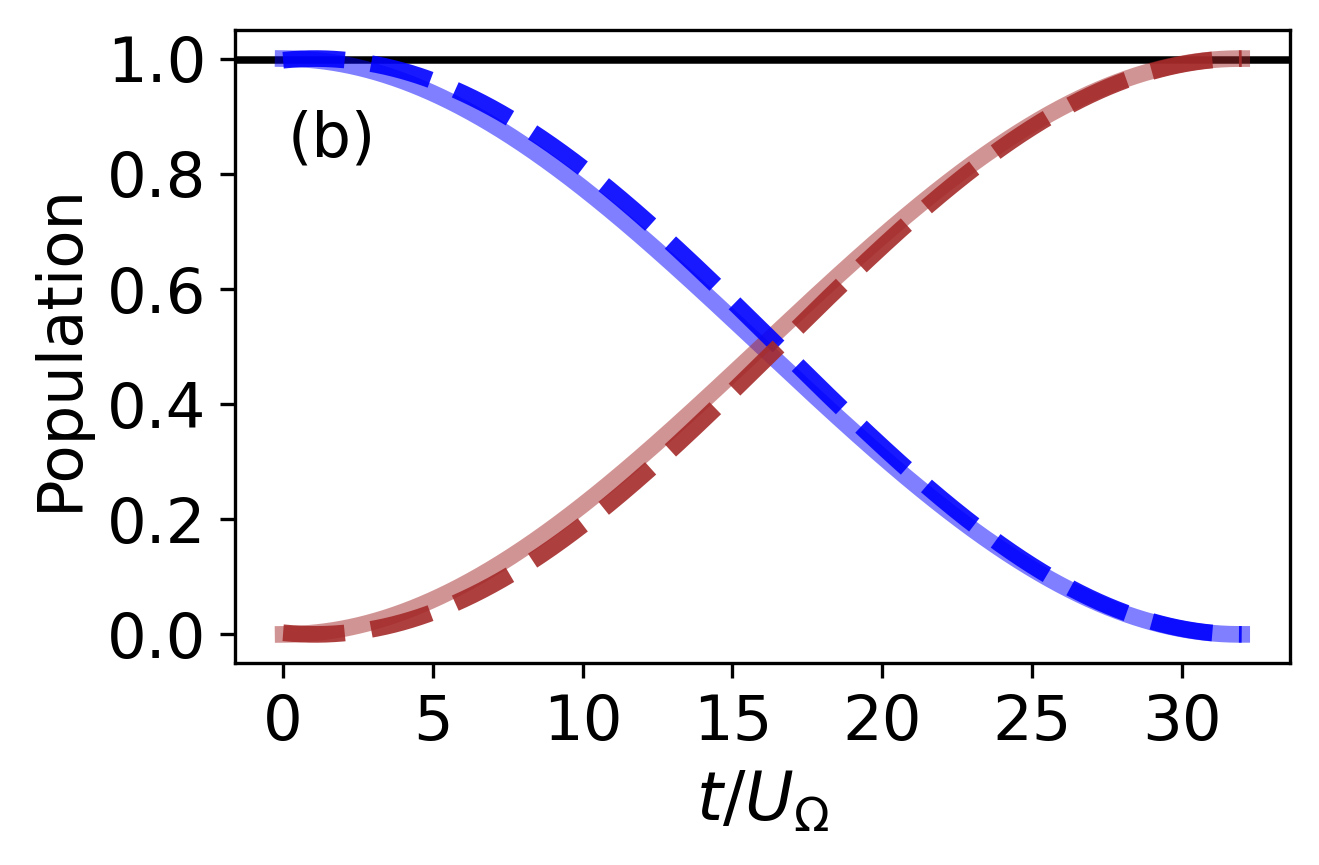}
    \includegraphics[width=0.49\linewidth]{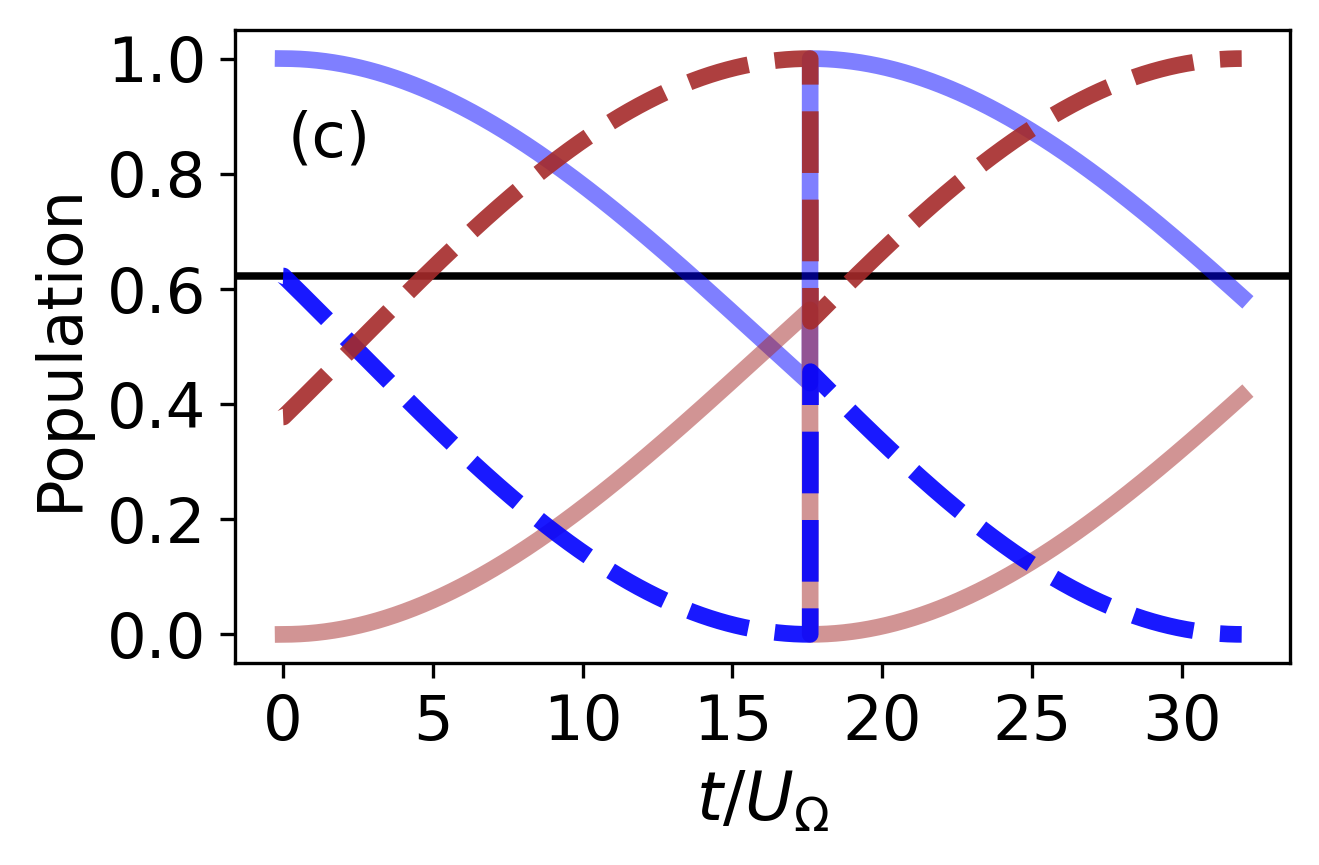}
    \includegraphics[width=0.49\linewidth]{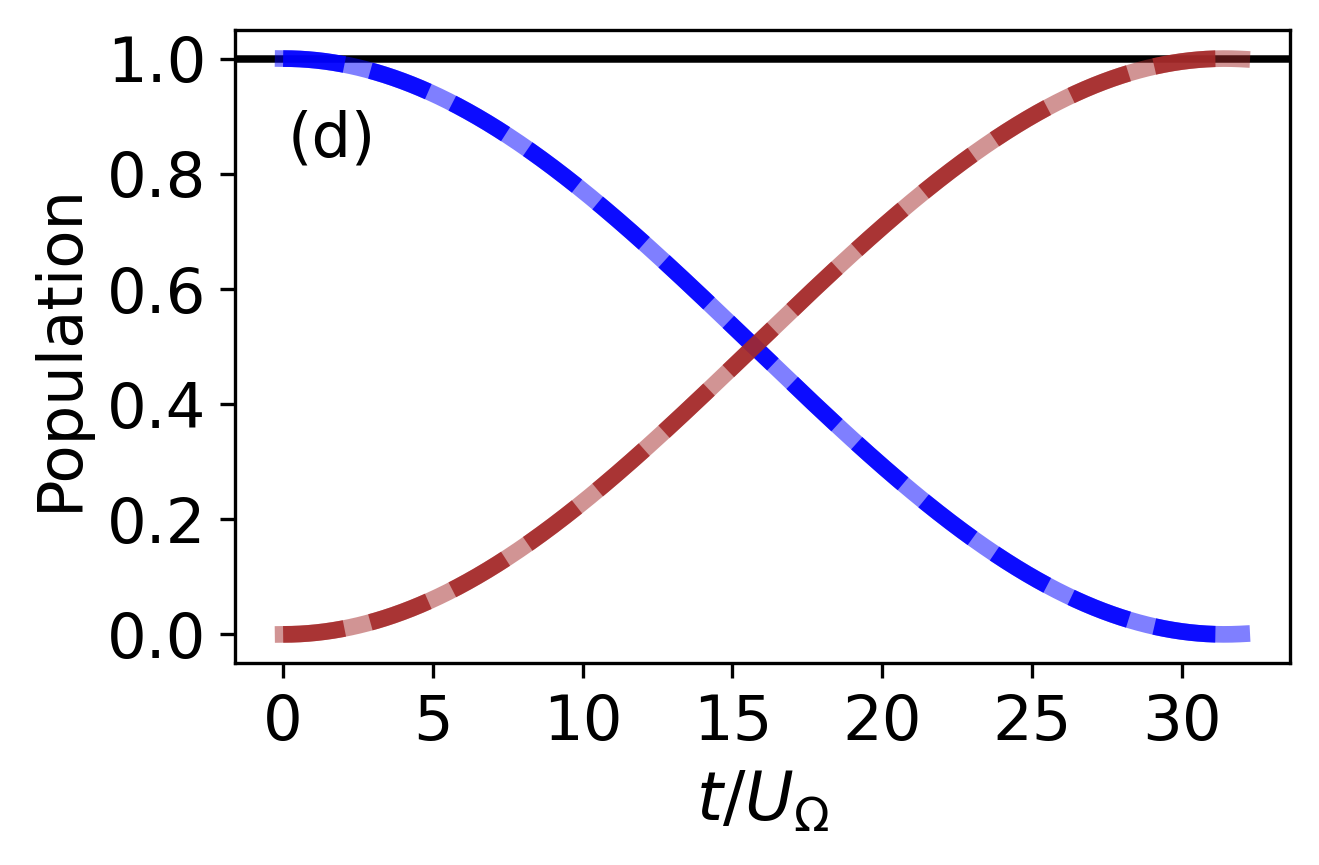}
    \caption{Single forward and reverse trajectories for the no-jump and jump cases at different final measurement times. (a) No-jump trajectory with the final measurement time $\tau/U_\Omega$ corresponding to maximum coherence. The blue and brown solid curves represent the forward population dynamics of the two-level system, with blue and brown denoting the ground- and excited-state populations, respectively. The dashed curves represent the corresponding populations along the reverse trajectory, which evolves from the final time $\tau/U_\Omega$ to $t=0$. (b) No-jump trajectory with the final measurement time $\tau/U_\Omega$ corresponding to minimum coherence. (c) Jump trajectory. (d) Unitary evolution ($\gamma=0$), shown for comparison with the no-jump case in (b). As can be seen, under unitary evolution, the reverse trajectory retraces the forward trajectory exactly, whereas this is not the case for the no-jump trajectory in (b). The black solid horizontal line indicates the value of $\Delta$, which corresponds to the projection of the normalized reverse state onto the basis corresponding to the initial forward measurement, i.e., $\Theta_s\Pi_i\Theta_s^\dagger$. The parameters are the same as those in Fig. \ref{Fig: Thermal_fluc}.}
    \label{Fig: Single_traj_coherence}
\end{figure}

We observe that the bound $-\langle\ln\Delta\rangle$ exhibits an oscillatory dependence on the evolution time $\tau$, varying approximately between $0$ and $\ln 2$. This time dependence is closely related to the coherence generated by the resonant drive. In particular, when the system is initially prepared in the state $|g\rangle$, it develops maximum coherence at times $\tau\approx t_{g\rightarrow e}/2$. At these times, the corresponding value of $\Delta$ is close to $1/2$, resulting in a bound close to $\ln 2$. Conversely, at $\tau=t_{g\rightarrow e}$, the coherence vanishes, and $\Delta$ approaches unity, causing the bound to approach zero.
Thus, the oscillations of the bound reflect the periodic generation and suppression of coherence during the driven
evolution. This behavior can also be understood in terms of individual quantum trajectories, as illustrated in Fig.~\ref{Fig: Single_traj_coherence}. 
A similar behavior is observed when the system is initially prepared in the state $|e\rangle$. In this case, maximum coherence develops at $\tau\approx t_{e\rightarrow g}/2$, and the coherence vanishes at $\tau=t_{e\rightarrow g}$. The corresponding expression for $t_{g\rightarrow e}$ and $t_{e\rightarrow g}$ is provided in the Appendix \ref{appendix:transfer_times}.
Therefore, the time dependence of the bound originates from the interplay between coherent evolution and stochastic
quantum-jump processes.

A similar behavior is observed for the upper bound in the case of the thermal initial state considered above, as shown in Fig.~\ref{Fig: Thermal_fluc}. At times \(\tau\) corresponding to maximum coherence, the upper bound \(\langle S_c+\ln 2\rangle\) approaches \(\langle S\rangle\). This behavior is again attributed to the corresponding behavior of \(\Delta\), for which \(\ln\Delta\) remains close to \(-\ln 2\) at these times.

The quantity $\Delta$ can be determined by knowing the time at which the first jump occurs in the forward process see Fig.~\ref{Fig: Single_traj_coherence}. Once the state immediately after the jump is known, we take its orthogonal state and evolve it under the reverse no-jump operator $\tilde{M}_0$. The value of $\Delta$ is then obtained by calculating the normalized projection of the evolved state onto the ground-state subspace $\Pi_g$. Thus, $\Delta$ can be evaluated directly from the first-jump time and the corresponding post-jump state, without requiring the full reverse trajectory .

\begin{figure}[t]
    \centering
    \includegraphics[width=0.49\linewidth]{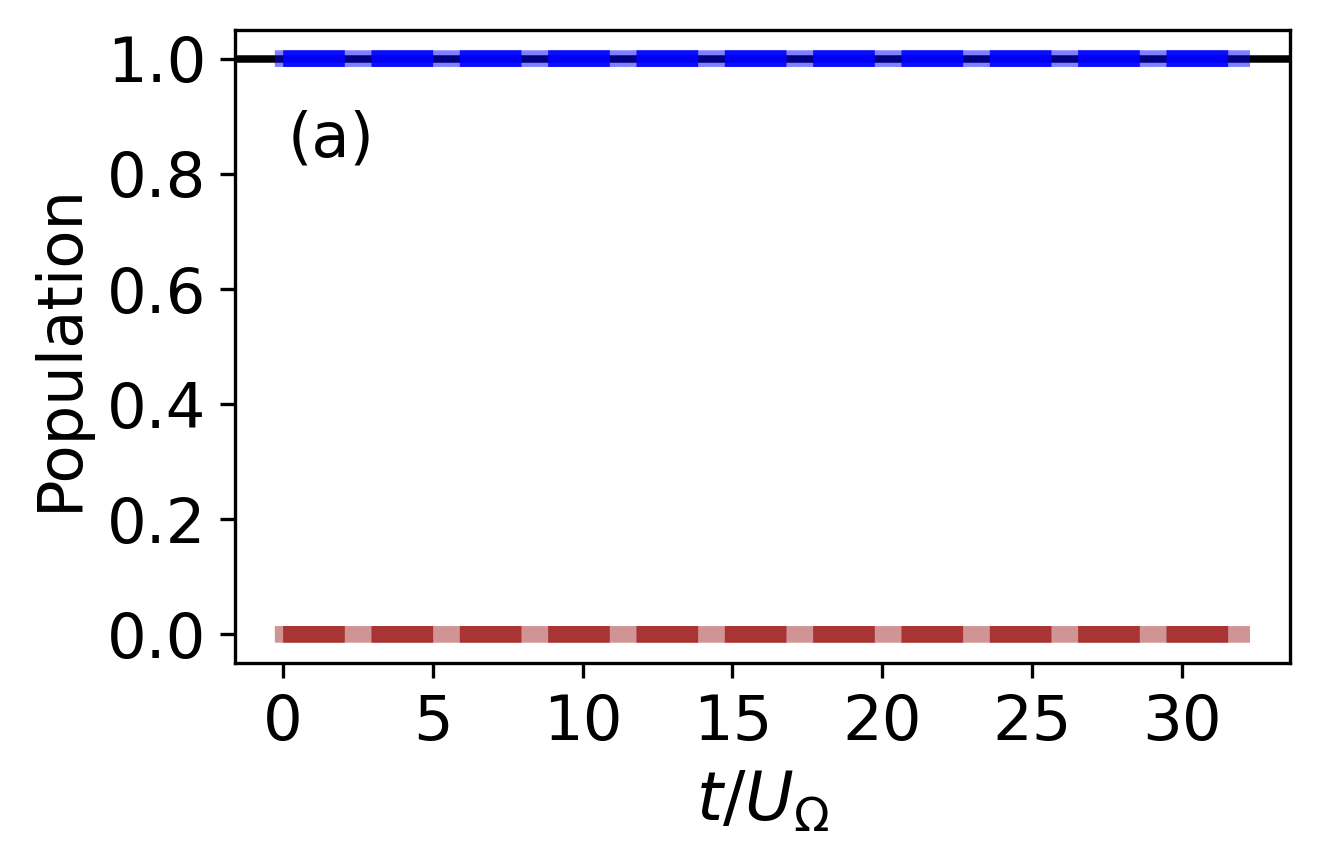}
    \includegraphics[width=0.49\linewidth]{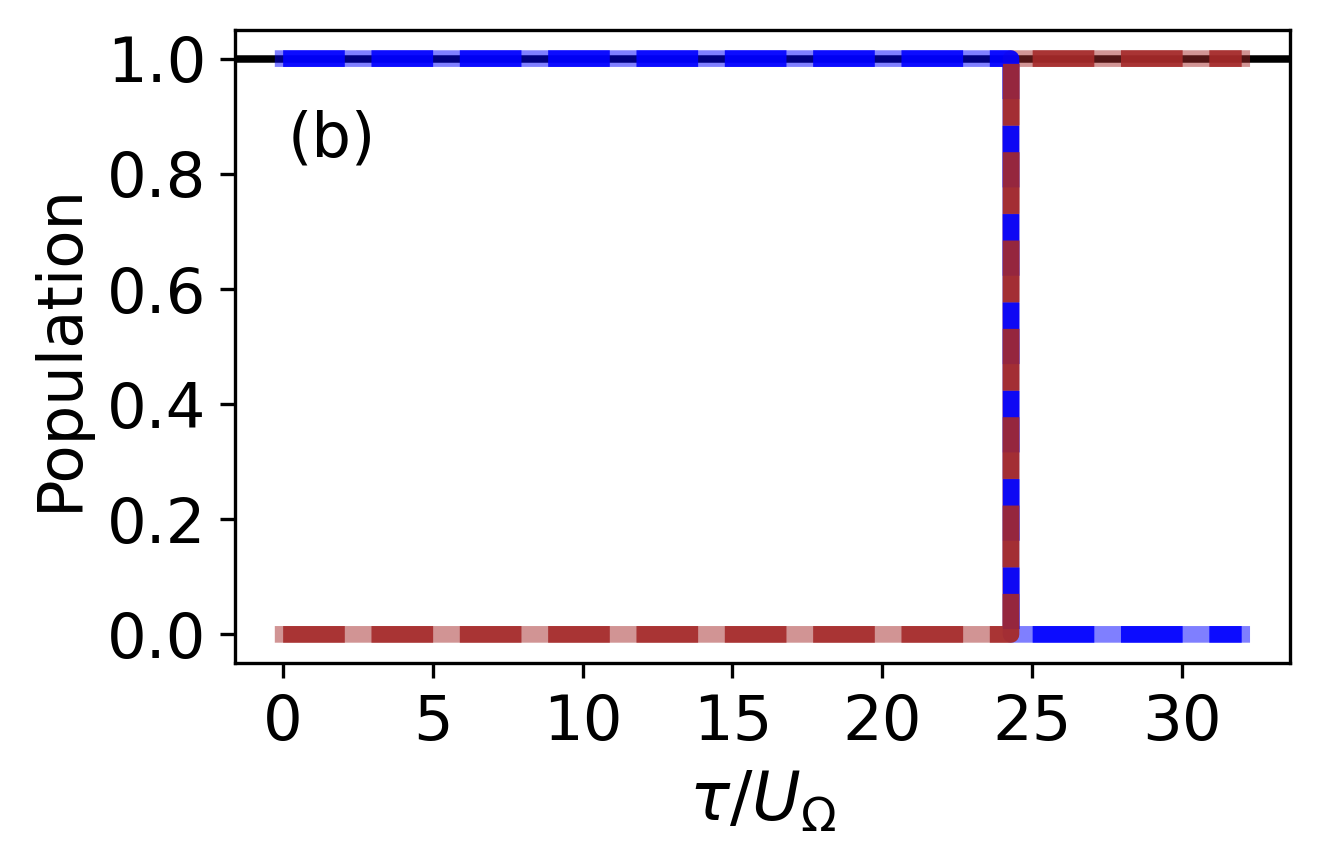}
    \caption{Single forward and reverse trajectories for the no-jump and jump cases in the absence of coherent evolution. (a) No-jump case. The blue and brown solid curves represent the forward population dynamics of the two-level system, with blue and brown denoting the ground- and excited-state populations, respectively. The dashed curves represent the corresponding populations along the reverse trajectory, which evolves from the final measurement time $\tau/U_\Omega$ to $t=0$. The black solid horizontal line indicates the value of $\Delta$. (b) Jump case. In both the jump and no-jump cases, the normalized state obtained from the reverse trajectory returns to the initial state of the forward process, yielding $\Delta=1$. Consequently, the non-Hermitian contribution also cancels in the entropy calculation. This cancellation occurs because the system undergoes no coherent evolution. The parameters are the same as those in Fig. \ref{Fig: Thermal_fluc}, with $\epsilon=0$.}
\label{Fig:incoherent_Single_traj}
\end{figure}

We observe that, for both choices of the initial state of the system, the normalized state obtained from the reverse trajectory in the absence of coherent evolution returns to the initial state of the forward process, as illustrated in Fig.~\ref{Fig:incoherent_Single_traj}. This holds for both the jump and no-jump cases, yielding \(\Delta=1\) at all times.
In contrast, for coherent processes, the normalized reverse-trajectory state does not necessarily return to the initial forward state, as illustrated in Fig.~\ref{Fig: Single_traj_coherence}. This behavior can persist even in the no-jump case (including the no-jump evolution following the final projective measurement) and can be attributed to the non-Hermitian effective evolution generated by \(M_0\), as illustrated in Fig.~\ref{Fig: Single_traj_coherence}(b).
For example, consider a system initially prepared in the state \(|e\rangle\), which evolves under the forward dynamics until \(t=t_{e\rightarrow g}\), at which point the system reaches the state \(|g\rangle\). The final projective measurement therefore projects the system onto \(|g\rangle\) with unit probability, without involving a quantum jump. Now, consider the reverse trajectory initiated from this state \(|g\rangle\) and evolved for a duration \(t_{e\rightarrow g}\). Owing to the non-Hermitian effective evolution, the normalized reverse-trajectory state does not return to the initial state \(|e\rangle\). A more detailed discussion of this behavior is provided in Appendix \ref{appendix:transfer_times}.
Consequently, the value of \(\Delta\), which is a normalized projection onto the ground-state subspace, satisfies \(0<\Delta\leq 1\).
Therefore, the CE also accounts for the entropy contribution arising from the non-Hermitian effective evolution of the no-jump reverse trajectory, which is absent in the TPM entropy. In other words, although the no-jump trajectory carries no entropy-exchange contribution with the environment in the TPM description (i.e., \(s_0=0)\), the contribution associated with the non-Hermitian effective evolution induced by the environment in the presence of coherent dynamics is captured by the CE.
Note that this contribution is distinct from the effect of quantum jumps, which leads to a nonzero value of \(\Delta\), as shown in Fig.~\ref{Fig: Single_traj_coherence}(c).

\section{Conclusion}
\label{Conclusion}

In this work, we have introduced a fluctuating entropy production, termed coherence entropy (CE), to account for the inability of a quantum system to return to its initial state along a single trajectory in the presence of quantum coherence within the two-point measurement (TPM) scheme. By exploiting the fluctuation theorem properties of the CE, we have derived bounds on the TPM entropy. In particular, when the system is initially prepared in a thermal mixed state, the CE provides an upper bound on the average TPM entropy, whereas it provides a lower bound when the system is initially prepared in a pure state. These bounds arise from the presence of quantum coherence and the inability of the conventional TPM scheme to fully account for its contribution to entropy production due to the projective measurements involved. In the absence of coherence, the CE reduces to the conventional TPM entropy, and the corresponding bounds recover the equality associated with the incoherent case. We have further illustrated these results using a two-level quantum system governed by a Lindblad master equation.
In the Lindblad dynamics, the no-jump evolution does not contribute to entropy exchange with the environment. However, owing to the effective non-Hermitian evolution during a no-jump trajectory, the system generally fails to return to its initial state when coherent dynamics is present. The CE captures this contribution, which is not accounted for by the conventional TPM entropy. We have also shown that the bounds exhibit an oscillatory dependence on the final measurement time. In particular, the bound reaches its maximum when the final projective measurement is performed at a time corresponding to maximum coherence in the system, whereas it reaches a minimum when the system exhibits relatively low coherence. Furthermore, we find that, for smaller decay rates and shorter final measurement times, the bound obtained from the integral fluctuation theorem of the CE is tighter than the conventional bound. These results highlight the role of quantum coherence in entropy production and establish CE as a useful supplement to the conventional TPM description of quantum thermodynamic processes. 

\section*{Acknowledgement}
This work is supported by MoE, Government of India (Grant No. MoE-STARS/STARS-2/2023-0161).

\vspace{15mm}
\appendix

\section{$\Delta$ Relation}
\label{appendix:Delta Relation}

The relation for \(\Delta\) is given by
\begin{equation}
\label{Delta}
\Delta=
\frac{
    \operatorname{Tr}(\Pi_f\mathcal{T}\Pi_i\mathcal{T}^\dagger)
    }{
    \operatorname{Tr}(\mathcal{T}^\dagger\Pi_f\mathcal{T})
    }.
\end{equation}
This expression can also be written as
\begin{equation}
\begin{aligned}
\Delta
={}&
\frac{
e^{-\sigma}P_f
\operatorname{Tr}\left(
\Theta_s\mathcal{T}^\dagger\Theta_s^\dagger
\Theta_s\Pi_f\Theta_s^\dagger
\Theta_s\mathcal{T}\Theta_s^\dagger
\Theta_s\Pi_i\Theta_s^\dagger
\right)
}{
e^{-\sigma}P_f
\operatorname{Tr}\left(
\Theta_s\mathcal{T}^\dagger\Theta_s^\dagger
\Theta_s\Pi_f\Theta_s^\dagger
\Theta_s\mathcal{T}\Theta_s^\dagger
\right)
}.
\end{aligned}
\end{equation}
Using the detailed-balance relation in Eq.~\eqref{DB}, we obtain
\begin{equation}
\label{Delta_reverse}
\Delta=
\frac{
\operatorname{Tr}\left(
\Theta_s\Pi_i\Theta_s^\dagger
\tilde{\mathcal{T}}\,
\Theta_sP_f\Pi_f\Theta_s^\dagger
\tilde{\mathcal{T}}^\dagger
\right)
}{
\operatorname{Tr}\left(
\tilde{\mathcal{T}}\,
\Theta_sP_f\Pi_f\Theta_s^\dagger
\tilde{\mathcal{T}}^\dagger
\right)
}.
\end{equation}

Thus, \(\Delta\) corresponds to the projection probability of the normalized reverse-trajectory state onto the subspace associated with \(\Theta_s\Pi_i\Theta_s^\dagger\). In particular, when \(\Pi_i=\Pi_g\), it is the \(\Theta_s\Pi_g\Theta_s^\dagger\) component of the normalized reverse-trajectory state.
The normalized state of the reverse trajectory is given by
\begin{equation}
\label{rho_reverse}
\ket{\tilde{\Psi}}\bra{\tilde{\Psi}}
=
\frac{
\tilde{\mathcal{T}}\,
\Theta_sP_f\Pi_f\Theta_s^\dagger
\tilde{\mathcal{T}}^\dagger
}{
\operatorname{Tr}\left(
\tilde{\mathcal{T}}\,
\Theta_sP_f\Pi_f\Theta_s^\dagger
\tilde{\mathcal{T}}^\dagger
\right)
}.
\end{equation}

Taking the ensemble average of the normalized reverse-trajectory states, weighted by the corresponding forward-trajectory probabilities, gives
\begin{equation}
\label{ensemble_normalized}
\begin{aligned}
\mathcal{E}\left(
\ket{\tilde{\Psi}}\bra{\tilde{\Psi}}
\right)
={}&
\sum_{i,f,\gamma}
P_i\operatorname{Tr}
\left(T_\gamma\Pi_iT_\gamma^\dagger\Pi_f\right)
\\
&\times
\frac{
\tilde{\mathcal{T}}_\gamma\,
\Theta_sP_f\Pi_f\Theta_s^\dagger
\tilde{\mathcal{T}}_\gamma^\dagger
}{
\operatorname{Tr}\left(
\tilde{\mathcal{T}}_\gamma\,
\Theta_sP_f\Pi_f\Theta_s^\dagger
\tilde{\mathcal{T}}_\gamma^\dagger
\right)
}.
\end{aligned}
\end{equation}

This ensemble average should be distinguished from the evolution of the initial ensemble of time-reversed final states,
\begin{equation}
\rho_{\mathrm{rev}}^{(0)}
=
\sum_f\Theta_sP_f\Pi_f\Theta_s^\dagger.
\end{equation}
The corresponding ensemble average, with the forward-trajectory probabilities used as weights, is
\begin{align}
\mathcal{E}\left(\rho_{\mathrm{rev}}^{(0)}\right)
={}&
\sum_{i,f,\gamma}
P_i\operatorname{Tr}
\left(T_\gamma\Pi_iT_\gamma^\dagger\Pi_f\right)
\nonumber\\
&\times
\frac{
\tilde{\mathcal{T}}_\gamma\,
\Theta_sP_f\Pi_f\Theta_s^\dagger
\tilde{\mathcal{T}}_\gamma^\dagger
}{
P_i\operatorname{Tr}
\left(T_\gamma\Pi_iT_\gamma^\dagger\Pi_f\right)
}
\nonumber\\
={}&
\sum_{i,f,\gamma}
\tilde{\mathcal{T}}_\gamma\,
\Theta_sP_f\Pi_f\Theta_s^\dagger
\tilde{\mathcal{T}}_\gamma^\dagger.
\label{ensemble_unnormalized}
\end{align}

The two ensemble averages, Eqs.~\eqref{ensemble_normalized} and \eqref{ensemble_unnormalized}, are generally different. The first involves the normalization of each reverse-trajectory state before taking the ensemble average, whereas the second involves the evolution of the unnormalized initial ensemble of time-reversed final states. Consequently, the normalization factors appearing in the two expressions are different, and the forward-trajectory probability weights do not generally cancel in Eq.~\eqref{ensemble_normalized}

\section{Evolution Times}
\label{appendix:transfer_times}
The effective Hamiltonian governing the evolution of the system in the no-jump case is given by
\begin{equation}
H_{\mathrm{eff}}
=\epsilon\sigma_x-\frac{i}{2}
\left(
\Gamma_+|g\rangle\langle g|
+\Gamma_-|e\rangle\langle e|
\right).
\end{equation}
We have considered \(\hbar=1\)
This Hamiltonian is obtained from Eq.~\eqref{K0} by transforming to the interaction picture with respect to the system Hamiltonian.

Using
\begin{equation}
|g\rangle\langle g|=\frac{I-\sigma_z}{2},
\qquad
|e\rangle\langle e|=\frac{I+\sigma_z}{2},
\end{equation}
the effective Hamiltonian can be expressed as
\begin{equation}
H_{\mathrm{eff}}
=-\frac{i\bar{\Gamma}}{2}I
+\epsilon\sigma_x
-\frac{i\Delta\Gamma}{4}\sigma_z,
\end{equation}
where
\begin{equation}
\bar{\Gamma}=\frac{\Gamma_++\Gamma_-}{2},
\qquad
\Delta\Gamma=\Gamma_--\Gamma_+.
\end{equation}
Defining
\begin{equation}
\lambda=\sqrt{\epsilon^2
-\frac{(\Delta\Gamma)^2}{16}},
\end{equation}
the evolution operator is given by
\begin{equation}
U_{\mathrm{eff}}(t)=e^{-\bar{\Gamma}t/2}
\left[
I\cos(\lambda t)
-i\frac{\epsilon\sigma_x-i\Delta\Gamma\sigma_z/4}
{\lambda}\sin(\lambda t)
\right].
\end{equation}

Consider the system initially prepared in the state $|e\rangle$.
The corresponding unnormalized evolved state is
\begin{equation}
\begin{aligned}
|\psi_e(t)\rangle
=e^{-\bar{\Gamma}t/2}\Bigg[
&-i\frac{\epsilon}{\lambda}
\sin(\lambda t)|g\rangle\\
&+\left(
\cos(\lambda t)
+\frac{\Delta\Gamma}{4\lambda}
\sin(\lambda t)
\right)|e\rangle
\Bigg].
\end{aligned}
\end{equation}
After normalization, we obtain
\begin{equation}
|\psi_e(t)\rangle_N=
\frac{A_e(t)|e\rangle-iB(t)|g\rangle}
{\sqrt{A_e^2(t)+B^2(t)}},
\end{equation}
where
\begin{equation}
A_e(t)=\cos(\lambda t)
-\frac{\Delta\Gamma}{4\lambda}\sin(\lambda t),
\end{equation}
and
\begin{equation}
B(t)=\frac{\epsilon}{\lambda}\sin(\lambda t).
\end{equation}

The system reaches the state $|g\rangle$, up to a global phase, when
$A_e(t)=0$. At this point, the coherence of the system vanishes.
Therefore,
\begin{equation}
\tan(\lambda t_{e\rightarrow g})
=\frac{4\lambda}{\Delta\Gamma}.
\end{equation}
The first positive transfer time is
\begin{equation}
t_{e\rightarrow g}
=\frac{1}{\lambda}
\left[
\frac{\pi}{2}
-\tan^{-1}\left(
\frac{\Delta\Gamma}{4\lambda}
\right)
\right].
\end{equation}
At this time,
\begin{equation}
|\psi_e(t_{e\rightarrow g})\rangle=-i|g\rangle.
\end{equation}
Thus, the system is transferred completely from $|e\rangle$ to
$|g\rangle$, and its coherence vanishes. Consequently, in the TPM
scheme, if the final projective measurement is performed in the
basis $\{|e\rangle,|g\rangle\}$, the system is projected onto
$|g\rangle$ with unit probability.

Now consider the reverse trajectory, which is initially prepared
in the state $|g\rangle$, obtained from the forward process after
an evolution time $t_{e\rightarrow g}$. The corresponding
unnormalized evolved state is
\begin{equation}
\begin{aligned}
|\widetilde{\psi}_g(t)\rangle
=e^{-\bar{\Gamma}t/2}\Bigg[
&\left(
\cos(\lambda t)
-\frac{\Delta\Gamma}{4\lambda}
\sin(\lambda t)
\right)|g\rangle\\
&-i\frac{\epsilon}{\lambda}
\sin(\lambda t)|e\rangle
\Bigg].
\end{aligned}
\end{equation}
The corresponding normalized state is
\begin{equation}
|\widetilde{\psi}_g(t)\rangle_N=
\frac{A_g(t)|g\rangle-iB(t)|e\rangle}
{\sqrt{A_g^2(t)+B^2(t)}},
\end{equation}
where
\begin{equation}
A_g(t)=\cos(\lambda t)
+\frac{\Delta\Gamma}{4\lambda}\sin(\lambda t).
\end{equation}
Here, the effective Hamiltonian governing the reverse trajectory
is the same as that of the forward trajectory, as can be verified
from Eq.~\eqref{DB} for $s_0=0$.

The system reaches the state $|e\rangle$, up to a global phase,
when $A_g(t)=0$. Hence, the first positive transfer time is
\begin{equation}
t_{g\rightarrow e}
=\frac{1}{\lambda}
\left[
\frac{\pi}{2}
+\tan^{-1}\left(
\frac{\Delta\Gamma}{4\lambda}
\right)
\right].
\end{equation}
At this time,
\begin{equation}
|\psi_g(t_{g\rightarrow e})\rangle=-i|e\rangle.
\end{equation}

The difference between the two transfer times is
\begin{equation}
t_{g\rightarrow e}-t_{e\rightarrow g}
=\frac{2}{\lambda}
\tan^{-1}\left(
\frac{\Delta\Gamma}{4\lambda}
\right).
\end{equation}
Thus, the asymmetry between the decay rates leads to different
transfer times. Consequently, owing to the effective non-Hermitian
evolution, the reverse no-jump trajectory does not return the
system to its initial state $|e\rangle$ at the forward transfer
time, since $t_{g\rightarrow e}<t_{e\rightarrow g}$ for
$\Delta\Gamma>0$. In this case, $\Delta<1$, indicating an
incomplete return to the initial state. This contribution is
accounted for by the CE. Therefore, even in the
absence of quantum jumps, the entropy exchange with the environment
is reflected in the coherence dynamics.

Adding the two transfer times gives
\begin{equation}
\begin{aligned}
t_{e\rightarrow g}+t_{g\rightarrow e}
&=\frac{1}{\lambda}
\left[
\frac{\pi}{2}
-\tan^{-1}\left(\frac{\Delta\Gamma}{4\lambda}\right)
\right.\\
&\qquad\left.
+\frac{\pi}{2}
+\tan^{-1}\left(\frac{\Delta\Gamma}{4\lambda}\right)
\right]\\
&=\frac{\pi}{\lambda}.
\end{aligned}
\end{equation}

Therefore, the full population period is
\begin{equation}
T_{\mathrm{pop}}
=t_{e\rightarrow g}+t_{g\rightarrow e}
=\frac{\pi}{\lambda}
=\frac{2\pi}{\Omega_{\mathrm{eff}}},
\end{equation}
where
\begin{equation}
\Omega_{\mathrm{eff}}=2\lambda
=\sqrt{
4\epsilon^2
-\frac{(\Gamma_--\Gamma_+)^2}{4}
}.
\end{equation}

Consequently, when the system is initially prepared in
$|e\rangle$, it reaches $|g\rangle$ at $t_{e\rightarrow g}$
and returns to $|e\rangle$ at $T_{\mathrm{pop}}$.
Therefore, if the reverse process is initiated at this full
population period, the reverse trajectory returns to the initial
state $|e\rangle$. In this case, $\Delta=1$.
Although the normalized state returns to its initial basis state
after one population period, the intermediate population dynamics
are generally asymmetric under time reversal when
$\Gamma_+\neq\Gamma_-$.

\bibliography{ref}

@article{Jarzynski2011,
  author  = {Jarzynski, Christopher},
  title   = {Equalities and Inequalities: Irreversibility and the Second Law of Thermodynamics at the Nanoscale},
  journal = {Annual Review of Condensed Matter Physics},
  volume  = {2},
  pages   = {329--351},
  year    = {2011},
  doi     = {10.1146/annurev-conmatphys-062910-140506}
}

@article{Esposito2009,
  author  = {Esposito, Massimiliano and Harbola, Upendra and Mukamel, Shaul},
  title   = {Nonequilibrium Fluctuations, Fluctuation Theorems, and Counting Statistics in Quantum Systems},
  journal = {Reviews of Modern Physics},
  volume  = {81},
  number  = {4},
  pages   = {1665--1702},
  year    = {2009},
  doi     = {10.1103/RevModPhys.81.1665},
  eprint  = {0811.3717},
  archivePrefix = {arXiv}
}

@article{Campisi2011,
  author  = {Campisi, Michele and Hänggi, Peter and Talkner, Peter},
  title   = {Colloquium: Quantum Fluctuation Relations: Foundations and Applications},
  journal = {Reviews of Modern Physics},
  volume  = {83},
  number  = {3},
  pages   = {771--791},
  year    = {2011},
  doi     = {10.1103/RevModPhys.83.771},
  eprint  = {1012.2268},
  archivePrefix = {arXiv}
}

@article{Jarzynski1997,
  author  = {Jarzynski, C.},
  title   = {Nonequilibrium Equality for Free Energy Differences},
  journal = {Physical Review Letters},
  volume  = {78},
  pages   = {2690--2693},
  year    = {1997},
  doi     = {10.1103/PhysRevLett.78.2690},
  eprint  = {cond-mat/9610209},
  archivePrefix = {arXiv}
}

@article{Crooks1999,
  author  = {Crooks, G. E.},
  title   = {Entropy Production Fluctuation Theorem and the Nonequilibrium Work Relation for Free Energy Differences},
  journal = {Physical Review E},
  volume  = {60},
  pages   = {2721--2726},
  year    = {1999},
  doi     = {10.1103/PhysRevE.60.2721},
  eprint  = {cond-mat/9901352},
  archivePrefix = {arXiv}
}

@article{Crooks2008,
  author  = {Crooks, Gavin E.},
  title   = {Quantum Operation Time Reversal},
  journal = {Physical Review A},
  volume  = {77},
  number  = {3},
  pages   = {034101},
  year    = {2008},
  doi     = {10.1103/PhysRevA.77.034101}
}

@article{Seifert2005,
  author  = {Seifert, U.},
  title   = {Entropy Production along a Stochastic Trajectory and an Integral Fluctuation Theorem},
  journal = {Physical Review Letters},
  volume  = {95},
  pages   = {040602},
  year    = {2005},
  doi     = {10.1103/PhysRevLett.95.040602}
}

@article{Liphardt2002,
  author  = {Liphardt, J. and Dumont, S. and Smith, S. B. and
             Tinoco, I. Jr. and Bustamante, C.},
  title   = {Equilibrium Information from Nonequilibrium Measurements
             in an Experimental Test of Jarzynski's Equality},
  journal = {Science},
  volume  = {296},
  number  = {5574},
  pages   = {1832--1835},
  year    = {2002},
  doi     = {10.1126/science.1071152}
}

@article{Ritort2002,
  author  = {Ritort, F. and Bustamante, C. and Tinoco, I. Jr.},
  title   = {A Two-State Kinetic Model for the Unfolding of Single
             Molecules by Mechanical Force},
  journal = {Proceedings of the National Academy of Sciences},
  volume  = {99},
  number  = {21},
  pages   = {13544--13548},
  year    = {2002},
doi = {10.1073/pnas.172525099},
URL = {https://www.pnas.org/doi/abs/10.1073/pnas.172525099}
}

@article{Toyabe2010,
  author  = {Toyabe, S. and Sagawa, T. and Ueda, M. and
             Muneyuki, E. and Sano, M.},
  title   = {Experimental Demonstrations of Information-to-Energy
             Conversion and Validation of the Generalized
             Jarzynski Equality},
  journal = {Nature Physics},
  volume  = {6},
  pages   = {988--992},
  year    = {2010},
  doi     = {10.1038/nphys1821}
}

@article{Saira2012,
  author  = {Saira, O. P. and Yoon, Y. and Tanttu, T. and
             Mottönen, M. and Averin, D. V. and Pekola, J. P.},
  title   = {Test of the Jarzynski and Crooks Fluctuation Relations
             in an Electronic System},
  journal = {Physical Review Letters},
  volume  = {109},
  pages   = {180601},
  year    = {2012},
  doi     = {10.1103/PhysRevLett.109.180601}
}

@article{Berut2013,
  author  = {B{\'e}rut, A. and Petrosyan, A. and Ciliberto, S.},
  title   = {Detailed Jarzynski Equality Applied to a Logically
             Irreversible Procedure},
  journal = {Europhysics Letters},
  volume  = {103},
  pages   = {60002},
  year    = {2013},
  doi     = {10.1209/0295-5075/103/60002},
  eprint  = {1302.4417},
  archivePrefix = {arXiv}
}

@article{Batalhao2014,
  author  = {Batalh{\~a}o, T. B. and Souza, A. M. and Mazzola, L. and
             Auccaise, R. and Sarthour, R. S. and Oliveira, I. S. and
             Goold, J. and De Chiara, G. and Paternostro, M. and
             Serra, R. M.},
  title   = {Experimental Reconstruction of Work Distribution and
             Verification of the Fluctuation Theorem in a
             Quantum-Enhanced Experiment},
  journal = {Physical Review Letters},
  volume  = {113},
  pages   = {140601},
  year    = {2014},
  doi     = {10.1103/PhysRevLett.113.140601}
}

@article{Naghiloo2018,
  author  = {Naghiloo, M. and Alonso, J. J. and Romito, A. and
             Lutz, E. and Murch, K. W.},
  title   = {Information Gain and Loss for a Quantum Maxwell's Demon},
  journal = {Physical Review Letters},
  volume  = {121},
  number  = {3},
  pages   = {030604},
  year    = {2018},
  doi     = {10.1103/PhysRevLett.121.030604}
}

@article{Naghiloo2020,
  author  = {Naghiloo, M. and Tan, D. and Harrington, P. M. and
             Alonso, J. J. and Lutz, E. and Romito, A. and
             Murch, K. W.},
  title   = {Heat and Work Along Individual Trajectories of a Quantum Bit},
  journal = {Physical Review Letters},
  volume  = {124},
  number  = {11},
  pages   = {110604},
  year    = {2020},
  doi     = {10.1103/PhysRevLett.124.110604}
}

@article{Rossi2020,
  author  = {Rossi, M. and Mancino, L. and Landi, G. T. and
             Paternostro, M. and Schliesser, A. and Belenchia, A.},
  title   = {Experimental Assessment of Entropy Production in a
             Continuously Measured Mechanical Resonator},
  journal = {Physical Review Letters},
  volume  = {125},
  number  = {8},
  pages   = {080601},
  year    = {2020},
  doi     = {10.1103/PhysRevLett.125.080601}
}

@article{Alonso2016,
  author  = {Alonso, J. J. and Lutz, E. and Romito, A.},
  title   = {Thermodynamics of Weakly Measured Quantum Systems},
  journal = {Physical Review Letters},
  volume  = {116},
  number  = {8},
  pages   = {080403},
  year    = {2016},
  doi     = {10.1103/PhysRevLett.116.080403}
}

@article{DiStefano2018,
  author  = {Di Stefano, P. G. and Alonso, J. J. and Lutz, E. and
             Falci, G. and Paternostro, M.},
  title   = {Nonequilibrium Thermodynamics of Continuously Measured
             Quantum Systems: A Circuit QED Implementation},
  journal = {Physical Review B},
  volume  = {98},
  number  = {14},
  pages   = {144514},
  year    = {2018},
  doi     = {10.1103/PhysRevB.98.144514},
  eprint  = {1704.00574},
  archivePrefix = {arXiv}
}

@article{Manzano2022,
  author  = {Manzano, Gonzalo and Zambrini, Roberta},
  title   = {Quantum Thermodynamics under Continuous Monitoring:
             A General Framework},
  journal = {AVS Quantum Science},
  volume  = {4},
  number  = {2},
  pages   = {025302},
  year    = {2022},
  doi     = {10.1116/5.0079886}
}

@article{Allahverdyan2014,
  author  = {Allahverdyan, A. E.},
  title   = {Nonequilibrium Quantum Fluctuations of Work},
  journal = {Physical Review E},
  volume  = {90},
  number  = {3},
  pages   = {032137},
  year    = {2014},
  doi     = {10.1103/PhysRevE.90.032137}
}

@article{PerarnauLlobet2017,
  author  = {Perarnau-Llobet, Marti and Baumer, Elisa
             and Hovhannisyan, Karen V. and Huber, Marcus
             and Acin, Antonio},
  title   = {No-Go Theorem for the Characterization of Work
             Fluctuations in Coherent Quantum Systems},
  journal = {Physical Review Letters},
  volume  = {118},
  number  = {7},
  pages   = {070601},
  year    = {2017},
  doi     = {10.1103/PhysRevLett.118.070601}
}

@article{Landi2021,
  author  = {Landi, Gabriel T. and Paternostro, Mauro},
  title   = {Irreversible Entropy Production, from Quantum to Classical},
  journal = {Reviews of Modern Physics},
  volume  = {93},
  number  = {3},
  pages   = {035008},
  year    = {2021},
  doi     = {10.1103/RevModPhys.93.035008}
}

@article{Yi2013,
  author  = {Yi, Juyeon and Kim, Yong Woon},
  title   = {Nonequilibrium Work and Entropy Production by
             Quantum Projective Measurements},
  journal = {Physical Review E},
  volume  = {88},
  number  = {3},
  pages   = {032105},
  year    = {2013},
  doi     = {10.1103/PhysRevE.88.032105}
}

@article{Manzano2018,
  author  = {Manzano, Gonzalo and Horowitz, Jordan M. and
             Parrondo, Juan M. R.},
  title   = {Quantum Fluctuation Theorems for Arbitrary Environments:
             Adiabatic and Nonadiabatic Entropy Production},
  journal = {Physical Review X},
  volume  = {8},
  number  = {3},
  pages   = {031037},
  year    = {2018},
  doi     = {10.1103/PhysRevX.8.031037}
}

@article{Manzano2015,
  author  = {Manzano, Gonzalo and Horowitz, Jordan M. and
             Parrondo, Juan M. R.},
  title   = {Nonequilibrium Potential and Fluctuation Theorems
             for Quantum Maps},
  journal = {Physical Review E},
  volume  = {92},
  number  = {3},
  pages   = {032129},
  year    = {2015},
  doi     = {10.1103/PhysRevE.92.032129},
  eprint  = {1505.04201},
  archivePrefix = {arXiv}
}

@article{Talkner2007,
  author  = {Talkner, Peter and Lutz, Eric and Hanggi, Peter},
  title   = {Fluctuation Theorems: Work Is Not an Observable},
  journal = {Physical Review E},
  volume  = {75},
  number  = {5},
  pages   = {050102(R)},
  year    = {2007},
  doi     = {10.1103/PhysRevE.75.050102}
}

@article{Morikuni2017,
  author  = {Morikuni, Yohei and Tajima, Hiroyasu and Hatano, Naomichi},
  title   = {Quantum Jarzynski Equality of Measurement-Based Work Extraction},
  journal = {Physical Review E},
  volume  = {95},
  number  = {3},
  pages   = {032147},
  year    = {2017},
  doi     = {10.1103/PhysRevE.95.032147}
}

@article{Kafri2012,
  author  = {Kafri, Dvir and Deffner, Sebastian},
  title   = {Holevo's Bound from a General Quantum Fluctuation Theorem},
  journal = {Physical Review A},
  volume  = {86},
  number  = {4},
  pages   = {044302},
  year    = {2012},
  doi     = {10.1103/PhysRevA.86.044302}
}

@article{Kiely2023,
  author  = {Kiely, Anthony and O'Connor, Eoin and Fogarty, Thomas
             and Landi, Gabriel T. and Campbell, Steve},
  title   = {Entropy of the Quantum Work Distribution},
  journal = {Physical Review Research},
  volume  = {5},
  number  = {2},
  pages   = {L022010},
  year    = {2023},
  doi     = {10.1103/PhysRevResearch.5.L022010}
}

@article{Leggio2013,
  author  = {Leggio, B. and Napoli, A. and Messina, A. and Breuer, H.-P.},
  title   = {Entropy Production and Information Fluctuations along Quantum Trajectories},
  journal = {Physical Review A},
  volume  = {88},
  number  = {4},
  pages   = {042111},
  year    = {2013},
  doi     = {10.1103/PhysRevA.88.042111}
}

@article{Kwon2019,
  author  = {Kwon, Hyukjoon and Kim, M. S.},
  title   = {Fluctuation Theorems for a Quantum Channel},
  journal = {Physical Review X},
  volume  = {9},
  number  = {3},
  pages   = {031029},
  year    = {2019},
  doi     = {10.1103/PhysRevX.9.031029}
}

@article{Cwiklinski2015,
  author  = {Cwikli{\'n}ski, Piotr and Studzi{\'n}ski, Micha{\l}
             and Horodecki, Micha{\l} and Oppenheim, Jonathan},
  title   = {Limitations on the Evolution of Quantum Coherences:
             Towards Fully Quantum Second Laws of Thermodynamics},
  journal = {Physical Review Letters},
  volume  = {115},
  number  = {21},
  pages   = {210403},
  year    = {2015},
  doi     = {10.1103/PhysRevLett.115.210403}
}

@article{Santos2019,
  author  = {Santos, Jader P. and C{\'e}leri, Lucas C. and
             Landi, Gabriel T. and Paternostro, Mauro},
  title   = {The Role of Quantum Coherence in Non-Equilibrium
             Entropy Production},
  journal = {npj Quantum Information},
  volume  = {5},
  pages   = {23},
  year    = {2019},
  doi     = {10.1038/s41534-019-0138-y}
}

@article{Rodrigues2019,
  author  = {Rodrigues, Franklin L. S. and De Chiara, Gabriele
             and Paternostro, Mauro and Landi, Gabriel T.},
  title   = {Thermodynamics of Weakly Coherent Collisional Models},
  journal = {Physical Review Letters},
  volume  = {123},
  number  = {14},
  pages   = {140601},
  year    = {2019},
  doi     = {10.1103/PhysRevLett.123.140601}
}

@article{Campbell2026,
  author  = {Campbell, Steve and D'Amico, Irene and Ciampini, Mario A.
             and Anders, Janet and Ares, Natalia and Artini, Simone
             and Auff{\`e}ves, Alexia and Bassman Oftelie, Lindsay
             and Bettmann, Laetitia P. and Bonan{\c c}a, Marcus V. S.
             and others},
  title   = {Roadmap on Quantum Thermodynamics},
  journal = {Quantum Science and Technology},
  volume  = {11},
  number  = {1},
  pages   = {012501},
  year    = {2026},
  doi     = {10.1088/2058-9565/ae1e27}
}

@article{Manikandan2019,
  author  = {Manikandan, Sreenath K. and Elouard, Cyril and
             Jordan, Andrew N.},
  title   = {Fluctuation Theorems for Continuous Quantum Measurements
             and Absolute Irreversibility},
  journal = {Physical Review A},
  volume  = {99},
  number  = {2},
  pages   = {022117},
  year    = {2019},
  doi     = {10.1103/PhysRevA.99.022117}
}

@article{Funo2015,
  author  = {Funo, Ken and Murashita, Y{\^u}to and Ueda, Masahito},
  title   = {Quantum Nonequilibrium Equalities with Absolute Irreversibility},
  journal = {New Journal of Physics},
  volume  = {17},
  number  = {7},
  pages   = {075005},
  year    = {2015},
  doi     = {10.1088/1367-2630/17/7/075005}
}

@article{Dressel2017,
  author  = {Dressel, J. and Chantasri, A. and Jordan, A. N. and Korotkov, A. N.},
  title   = {Arrow of Time for Continuous Quantum Measurement},
  journal = {Physical Review Letters},
  volume  = {119},
  number  = {22},
  pages   = {220507},
  year    = {2017},
  doi     = {10.1103/PhysRevLett.119.220507}
}

@article{Harrington2019,
  author  = {Harrington, P. M. and Tan, D. and Naghiloo, M. and Murch, K. W.},
  title   = {Characterizing a Measurement-Induced Phase Transition in a
             Continuous Quantum Measurement},
  journal = {Physical Review Letters},
  volume  = {123},
  number  = {2},
  pages   = {020502},
  year    = {2019},
  doi     = {10.1103/PhysRevLett.123.020502}
}

@article{Maeda2023,
  author  = {Maeda, Kenji and Holdsworth, Tharon and
             Deffner, Sebastian and Sone, Akira},
  title   = {Detailed Fluctuation Theorem from the
             One-Time Measurement Scheme},
  journal = {Physical Review A},
  volume  = {108},
  number  = {5},
  pages   = {L050203},
  year    = {2023},
  doi     = {10.1103/PhysRevA.108.L050203}
}

\end{document}